\documentclass[12pt,a4paper]{article}
\usepackage[english]{babel}
\usepackage[utf8]{inputenc}
\usepackage{ragged2e} 
\usepackage{braket}
\usepackage{amsmath}
\usepackage{float}
\usepackage{multirow}
\usepackage[bookmarks=false,linkbordercolor={1 0 0},citebordercolor={0 1 0}]{hyperref}
\usepackage[table]{xcolor}
\usepackage{pdflscape}
\usepackage{booktabs}
\usepackage{adjustbox}
\usepackage{enumitem}
\definecolor{rowgray}{gray}{0.92}
\newcommand{\stk}[1]{$\vcenter{\hbox{\shortstack[c]{\strut #1\strut}}}$}
\newcommand{\crt}[1]{\parbox[c]{160pt}{\centering\vspace{1pt}\strut 
#1\strut\vspace{1pt}}}
\hypersetup{
    colorlinks=True,
    urlcolor = black,
    citecolor = red,
    linkcolor=red,
    }
\usepackage{array}
\usepackage{makecell}
\newcolumntype{C}[1]{>{\centering\arraybackslash}m{#1}}
\newcolumntype{L}[1]{>{\raggedright\arraybackslash}m{#1}}
\usepackage[left=2.00cm, right=2.00cm, top=2.00cm, bottom=2.00cm]{geometry}
\usepackage{authblk}
\usepackage{graphicx, caption}
\usepackage{soul}
\usepackage[resetlabels]{multibib}
\newcites{S}{Supplementary References}
\title{\Large\textbf{Pulsed Highly Non-degenerate Polarization Entanglement from a Linear Displacement Interferometer}}
\author[1,2\thanks{\color{blue}{ruiming.chua@tii.ae}}]{Rui Ming Chua}
\author[1]{Konstantin Katamadze}
\author[1]{Vadim Rodimin}
\author[1]{Yury Kurochkin}
\author[2,3]{Alexander Ling}
\author[1]{James A. Grieve}
\affil[1]{Quantum Research Centre, Technology Innovation Institute, Abu Dhabi, UAE}
\affil[2]{Centre for Quantum Technologies, 3 Science Drive 2, National University of Singapore, 117543 Singapore}
\affil[3]{Department of Physics, National University of Singapore, Blk S12, 2 Science Drive 3, 117551 Singapore}

\date{\today}
\begin{document}
\justifying
\sloppy
\maketitle
\begin{abstract}
{
We present the first pulsed, non-degenerate polarization entangled photon pair source based on the linear displacement interferometer. By harnessing the advantages of this geometry, 
broad, cross-band polarization entanglement was achieved in the near-infrared (850 nm) \& telecommunication O-band (1310 nm) with a broadband 800 fs pump laser.
With no spectral filtering, over 
a heralded idler photon spectrum of 35.6$\pm$0.4 nm in the 
telecommunication O-band, we obtained polarization correlations with a Clauser-Horne-Shimony-Holt (CHSH) $S$ parameter of 2.73$\pm$0.03 and a quantum state tomography fidelity of 0.978$\pm$0.016 with respect to the desired $\ket{\Phi^+}$ state.
With an 850$\pm$5 nm bandpass filter to remove photon pairs generated by the weaker pump spectral features, the $S$ parameter rises to 2.79$\pm$0.03\textemdash on par with the highest reported for pulsed operation. 
}
\end{abstract}

\section{Introduction}
{Entangled photon pairs 
are a resource for photonic quantum technologies which include quantum information processing \cite{PhotonicQuantumComputingRevModPhys.79.135,Computing_OBrien2003}, quantum metrology \cite{QuantumMetrologyGiovannetti2011,Polino2020PhotonicQuantumMetrology,Chen2022QuantumInterferometricMetrology,Katamadze2025BroadbandQOCT,Romanova2025CrossCorrelationQOCT}, and quantum communications \cite{QuantumCryptographyRevModPhys.74.145,ekert1991quantum,bennett1992quantum,ECOCTII}. Spontaneous Parametric Down Conversion (SPDC) has been utilized for entangled photon pair generation for quantum information research \cite{Couteau03072018, 1stEntangledSPDCSourceOuMandelPhysRevLett.61.50}, has been integral to many core experimental studies \cite{firstquantumteleportation,firstentanglementswapping}, and continues to remain relevant through substantial advances over the years \cite{1stPeriodicallyPoledCrystalMyers:95,1stExampleAperiodicPolingBranczyk:11,AperiodicPolingBenDixon:13,AperiodicpolingChen:19,AperiodicPolingSummaryPaperPhysRevA.98.053811}.\break
\newline
Polarization-entangled photon pairs have been generated using a variety of techniques, including type-II phase matching \cite{1stType2SPDCPhysRevLett.75.4337}, crossed or cascaded type-I crystals \cite{Kwiat1999UltrabrightSource,1stTwoType1SPDCPhysRevA.66.033816},
polarization Sagnac interferometers \cite{AnotherEarlySagnacPhysRevA.73.012316}, and parallel path, otherwise known as Linear Displacement Interferometer sources (LDIs), in which birefringent beam displacers define and recombine closely spaced parallel paths traversing in the same SPDC crystal \cite{Fiorentino:08Probablytheearliestlineardisplacementinterferometer,
PotentiallyFirstLinearDisplacementInterferometerPhysRevLett.105.253601}. 
Among these architectures, the LDI offers a comparatively compact layout with few critical alignment degrees of freedom, robust spatial overlap, while retaining access to the individual paths and allowing for the possibility of separate manipulation of the pump, signal and idler photons \cite{LohrmannLinearDisplacementInterferometer10.1063/1.5124416}.\break
\newline
To achieve high entanglement fidelity, these designs must preserve indistinguishability between two photon-pair generation processes. This becomes challenging for broadband and non-degenerate designs, which are increasingly employed in applications such as wavelength-multiplexed quantum communications \cite{Katamadze2022BroadbandBiphotonReview}, and for selecting band-specific advantages for the specific application in question \cite{LijiongShenChristian50kmPhysRevApplied.18.044075,chin2025highlynondegeneratepolarizationentangledphoton}. In particular, non-degenerate sources operating in both the near-infrared (850 nm) and the telecommunication O-band (1310 nm) offer efficient silicon detection-based heralding (signal arm) with low chromatic dispersion transmission in standard optical fiber (idler arm)\cite{ITU-TG652,NDCChua2022}.\break
\newline
In addition, pulsed operation also introduces an additional constraint\textemdash the alternative generation processes must remain indistinguishable relative to the temporal reference defined by the pump pulse. Otherwise, the differential group delay incurred can encode substantial which-path information, thereby reducing polarization-entanglement quality and the efficacy for multi-photon protocols, and often requires the use of specific temporal compensation strategies \cite{GriceTypeIINoExperimentPhysRevA.56.1627,
GriceTypeIIWithExperimentPhysRevA.57.R2289,
PotentiallyFirstMentionOfInterferometricTheoryPhysRevLett.83.955,
PotentiallyFirstMentionOfInterferometricExperimentPhysRevA.62.013814}.
As pulsed sources of entanglement receive more attention as a key primitive in quantum repeater architectures \cite{Briegel1998QuantumRepeaters}, effective solutions to these challenges become increasingly important.\break
\newline
Previous LDI sources have separately demonstrated pulsed operation \cite{Fiorentino:08Probablytheearliestlineardisplacementinterferometer,PotentiallyFirstLinearDisplacementInterferometerPhysRevLett.105.253601,Grayson2026}, better addressed the challenges of broadband polarization entanglement \cite{LohrmannLinearDisplacementInterferometer10.1063/1.5124416}, or the challenges of highly non-degenerate photon-pair generation \cite{Fiorentino:08Probablytheearliestlineardisplacementinterferometer,LijiongShenChristian50kmPhysRevApplied.18.044075}. One of the closest works involved that of Lee et al. (2021), which obtained pulsed, non-degenerate polarization entanglement with beam displacers albeit with $\chi^{(3)}$ nonlinearity \cite{Lee2020SagnacBD}. 
In this paper, we combine all three properties in a single LDI source based on Type-0 SPDC, which necessitated a closer examination of phase compensation in these systems. With 800 fs pump pulses, the source generates polarization-entangled photon pairs near 850~nm and 1310~nm over an SPDC bandwidth equivalent to 35.6$\pm$0.4~nm in the O-band, while birefringent dispersion compensation controls the wavelength-dependent relative phase across the emission spectrum. Completely unfiltered, this source featured a quantum state tomography fidelity of 0.978$\pm$0.016. With a 10 nm bandpass filter at 850 nm, we also measured polarization-correlation visibilities of 96.80$\pm$0.21\% in the D/A basis and a CHSH parameter of S = 2.79$\pm$0.03.\break}
\section{The Linear Displacement Interferometer in Pulsed SPDC}

\subsection{LDI Design Principles}

\begin{figure}[htbp]
\centering
\includegraphics[width=0.65\textwidth]{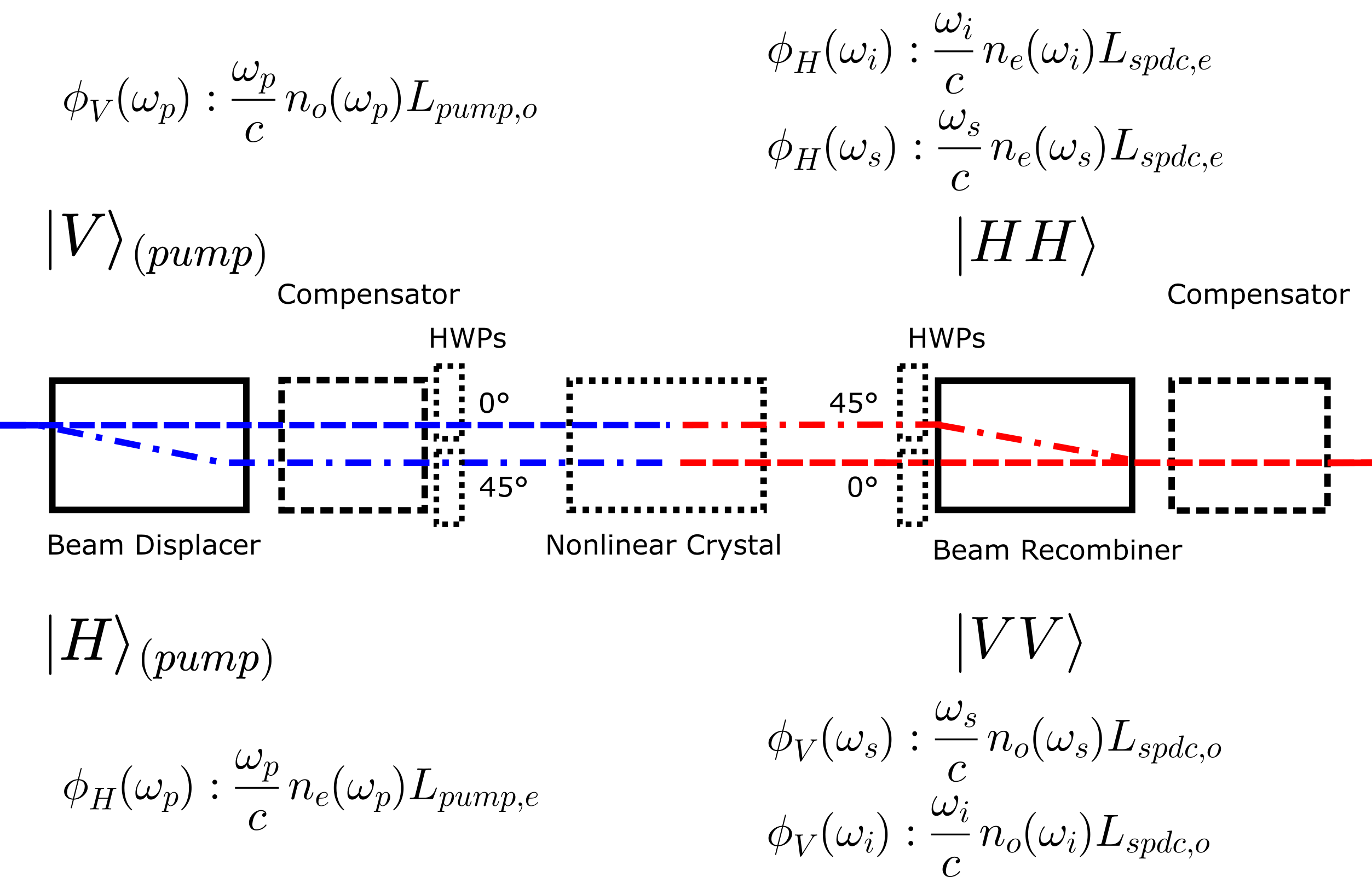}
\caption{The LDI when reduced to its core, defining components. The subscripts p, s, i, H, V, o and e refer to the pump, signal, idler, H polarization, V polarization, ordinary and extraordinary refractive indices respectively. The only significant source of wavelength-dependent phase fluctuation lies in the beam displacers and compensators (if used).\break}
\label{Figure LDI Schematic}
\end{figure}
{The LDI is fundamentally characterized by parallel beam displacement and recombination (Figure \ref{Figure LDI Schematic}). With proper manipulation of polarization states at different positions within the source, SPDC occurs within parallel paths and recombines to generate a superposition of correlated polarization states \cite{Fiorentino:08Probablytheearliestlineardisplacementinterferometer,PotentiallyFirstLinearDisplacementInterferometerPhysRevLett.105.253601,LohrmannLinearDisplacementInterferometer10.1063/1.5124416,LijiongShenChristian50kmPhysRevApplied.18.044075}. When performed indistinguishably, optimal polarization entanglement is generated \cite{LohrmannLinearDisplacementInterferometer10.1063/1.5124416}. For use in fiber optic communication systems, SPDC is typically coupled into single mode fibers and spatial domain becomes a non-factor. Then, the full two-photon state can be described by the frequency domain in the form of: \break}
\begin{equation}
{{\ket{\Psi}={\iint}d\omega_s}{d\omega_i}F(\omega_s,\omega_i)[e^{i\Phi_H(\omega_s,\omega_i)}\ket{HH}+e^{i\Phi_V(\omega_s,\omega_i)}\ket{VV}]}
\label{Equation 1}
\end{equation}
\newline
{where the subscripts s \& i represent the signal and idler photons, $F(\omega_s,\omega_i)$ the Joint Spectral Amplitude (JSA) from the SPDC phase-matching condition multiplied by the pump spectral envelope defining the region of concern for the source, and $\Phi_H(\omega_s,\omega_i)$ \& $\Phi_V(\omega_s,\omega_i)$ the total phase accumulated along the LDI for the paths resulting in the corresponding orthogonally polarized SPDC photons. The total phase accumulated along the LDI for each path in turn contains the phases incurred by its corresponding pump, signal and idler photons when propagating through the corresponding optical components in its path:\break}
\begin{equation}
\Phi_H(\omega_s,\omega_i) = \phi_V(\omega_p) + \phi_H(\omega_s) + \phi_H(\omega_i)
\label{Equation 2}
\end{equation}
\begin{equation}
\Phi_V(\omega_s,\omega_i) = \phi_H(\omega_p) + \phi_V(\omega_s) + \phi_V(\omega_i)
\label{Equation 3}
\end{equation}
\begin{equation}
\phi_{H,V}(\omega) = \frac{\omega}{c}\sum_k{n_k}(\omega)L_k
\label{Equation 4}
\end{equation}
\newline
where $c$ is the speed of light, $n_{k}$ is the ordinary or extraordinary refractive index of the $k$-th optical component in its path and $L_k$ is the length of the optical component respectively. Thus, equations \ref{Equation 2}, \ref{Equation 3} \& \ref{Equation 4} relate the phase relation of the LDI source with the physical components of the source and the crux of the LDI lies in the precise control of beam walk-off and phase through appropriately chosen optics \cite{PotentiallyFirstLinearDisplacementInterferometerPhysRevLett.105.253601,LohrmannLinearDisplacementInterferometer10.1063/1.5124416,LijiongShenChristian50kmPhysRevApplied.18.044075}. A functional LDI requires a sufficiently constant relative phase relation between its generation amplitudes, throughout its relevant bandwidth. This is because any wavelength-dependent phase variation essentially reveals ``which-path information'' that is detrimental to the quality of entanglement attainable.  The frequency and time domains are related by the Fourier Transform, hence, literature also refers to this requirement in terms of the elimination of the differences in the ``time-of-flight'' to within the relevant coherence lengths of the photons involved with the system.\break
\newpage
\subsection{LDI Design Challenges}
\begin{figure}[hbt]
\centering
\includegraphics[width=0.65\textwidth]{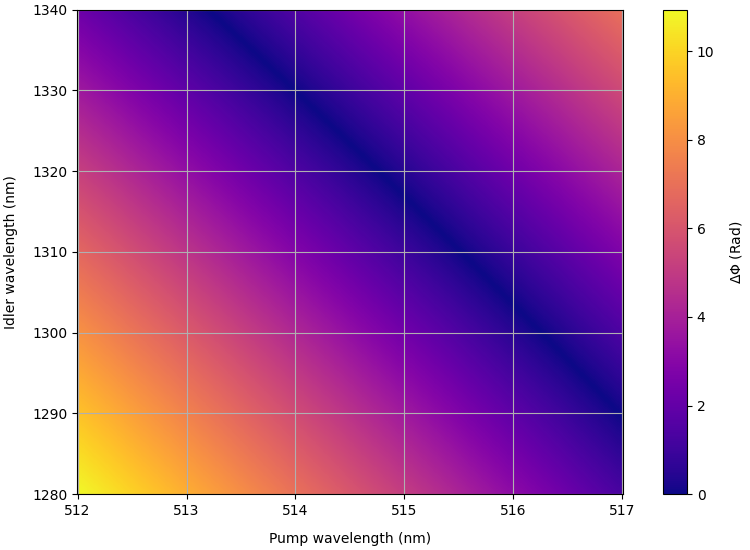}
\caption{Heatmap encompassing (and extending beyond) the JSA of the uncompensated source of this paper, to be discussed in later sections. Under pulsed operation, the broad spectral bandwidth of the pulsed pump and the resulting SPDC photons result in huge variations in the phase relation over the relevant wavelengths. This brings the use of the LDI in pulsed SPDC, particularly in the ultrafast regime, into question.\break}
\label{Figure Phase Map Uncompensated}
\end{figure}
{The main challenge of the LDI lies in the difficulty of attaining this constant relative phase relation. One can quantify this metric in terms of the variance of the relative phase over the relevant spectral region\textemdash a quantity which needs to be minimized to maximize the fidelity of the state and physically, the polarization correlation visibility \cite{WeinfurterCompensation10.1063/1.2924280,SPDCVisibilityTheoryCialdi_2009}. 
Since the LDI involves parallel beam displacement and recombination, there exist two distinct pathways in the interferometer. Therefore, the LDI is subject to greater phase variation/time of flight differences (Figure \ref{Figure Phase Map Uncompensated}). While the LDI geometry typically attempts to symmetrize the pathways by ensuring walk-off occurs once in each path, it remains asymmetric. Beam displacement occurs with the pump while beam recombination occurs with the SPDC photons (Figure \ref{Figure LDI Schematic}). The material is also birefringent, on top of the asymmetric path lengths. Dispersive components within the source quickly exacerbate the wavelength-dependent phase variation (Figure \ref{Figure Phase Map Uncompensated}). Highly non-degenerate continuous wave pumped SPDC is resilient to this problem \cite{LijiongShenChristian50kmPhysRevApplied.18.044075}, and the introduction of additional birefringent crystals as dispersion compensators provided a sufficient solution for broadband continuous wave pumped SPDC \cite{LohrmannLinearDisplacementInterferometer10.1063/1.5124416}. To our knowledge, whether such compensation is sufficient for a broadband femtosecond pump has not been tested so far.\break}
\newline
\newpage
\newpage
\section{Source Design}
\subsection{Specifications}
\begin{table}[h]
\centering
\caption{Source parameters defined by our laser and PPLN crystal and the expected SPDC spectrum simulated based on the resulting phase-matching conditions. 
The quoted parameters are based on manufacturer specifications. A pump wavelength of 515.52 nm with a spectral bandwidth of 0.39 nm (transform limited), 1.10 nm (specifications) \& 1 MHz (continuous wave lasers) for reference are featured in this table. The poling period of the PPLN crystal is 6.5 \textmu m, chosen for non-degenerate SPDC in $\approx$ 850 nm \& $\approx$ 1310 nm for a pump wavelength of 515 nm when the temperature of the crystal was set to 50$^\circ$C. At 515.52 nm, the temperature is expected to be 65$^\circ{C}$ and the simulations were based on that temperature.\break}
\label{Table: Source Parameters}
\setlength{\tabcolsep}{0.5em}
\renewcommand{\arraystretch}{1.2}
\begin{tabular}{C{3.5cm}C{3.5cm}C{3.5cm}C{3.5cm}}
 \Xhline{1.5pt}
 \multicolumn{4}{c}{Source Parameters} \\
 \Xhline{1.5pt}
 \multicolumn{2}{c}{Pump} & \multicolumn{2}{c}{SPDC} \\
 \multicolumn{2}{c}{(Specifications)} & \multicolumn{2}{c}{(Simulated from Pump Specifications)} \\
 \hline
 Wavelength      & 515.52 $\pm$ 0.55 nm (FWHM) & Poling Period & 6.5 $\mu$m \\
 Pulse Duration  & 800 fs               & Temperature   & 65 $^\circ$C \\
 Repetition Rate & 80 MHz               & Signal   & 15.79 nm \\
                 &                      & Idler    & 29.00 nm \\
 \hline
  \multicolumn{4}{c}{Transform Limited} \\
  Bandwidth & $\approx$ 0.39 nm & Signal & 5.65 nm \\
  & & Idler & 10.42 nm \\
  \hline
  \multicolumn{4}{c}{Continuous Wave} \\
  Bandwidth & $\approx$ 1 MHz & Signal & 0.47 nm\\
  & & Idler & 1.08 nm \\
  \hline
\end{tabular}
\end{table}
{For our source, we target non-degenerate SPDC producing photon pairs in the 850 nm and 1310 nm telecommunication O-band in order to utilize silicon heralding detection with the signal photons paired with low chromatic dispersion, Internet traffic-compatible transmission with the idler photons \cite{ITU-TG652}. For this purpose, we utilized a 515.52 $\pm$ 0.55 nm (FWHM) pulsed laser of 800 fs (FWHM) pulse duration operating with a repetition rate of 80 MHz as the source of pump photons (based on specifications). Feasible phase-matching conditions can be facilitated in Periodically Poled Lithium Niobate (PPLN) of poling period of 6.5~{\textmu}m (Table \ref{Table: Source Parameters}). Under broadband pumping conditions, broadband SPDC is expected. Compared to a continuous wave pump laser of 1 MHz linewidth or a transform-limited pump ($\approx$ FWHM 0.39 nm), the expected bandwidth of the SPDC spectrum is 0.47 nm, 5.65 nm and 15.79 nm  respectively for the signal photon and 1.08 nm, 10.42 nm and 29.00 nm respectively for the idler photon. To ensure good quality entanglement, the wavelength-dependent relative phase should be minimized within these respective bandwidths.\break}
\newline
\subsection{Layout}
\begin{figure}[H]
\centering
\includegraphics[width=0.85\textwidth]{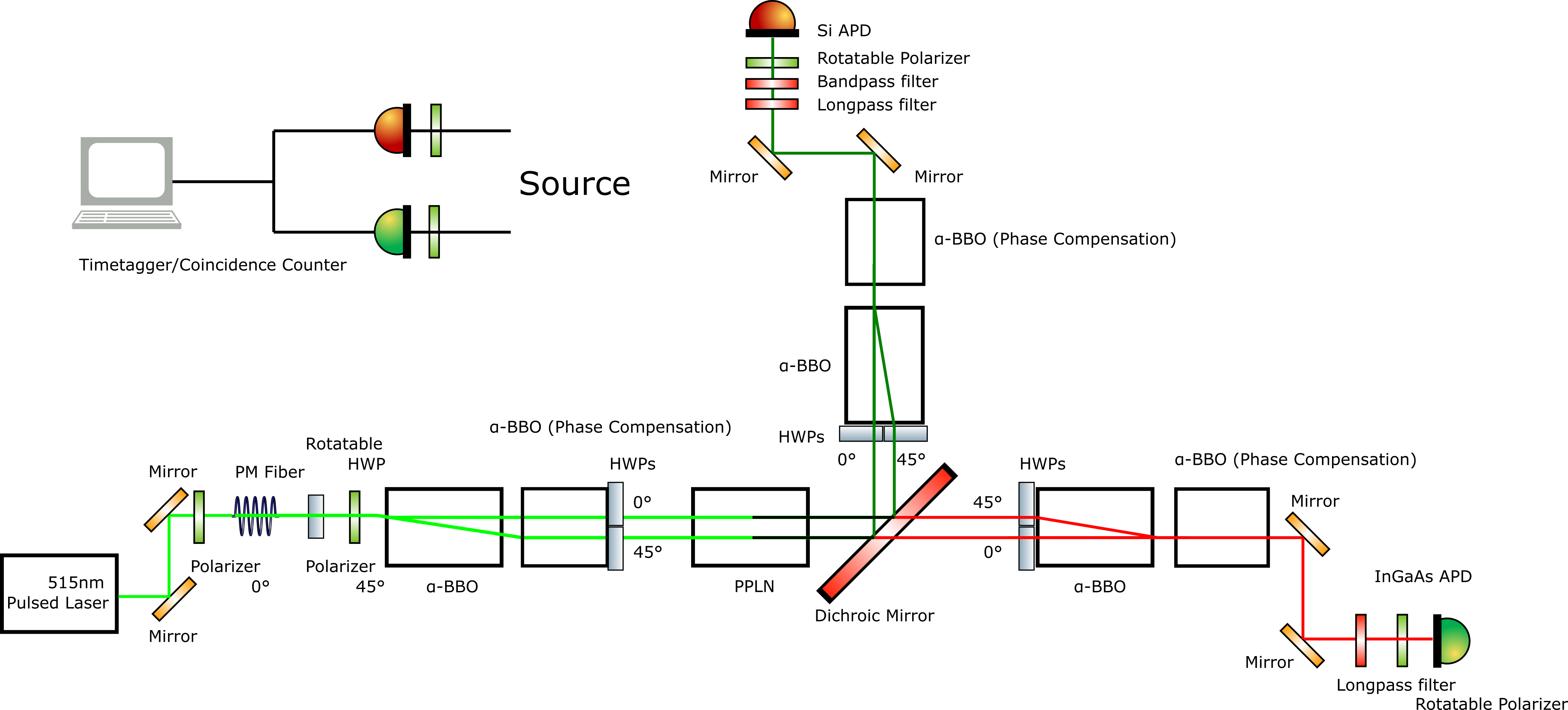}
\caption{Source configuration. Left to right) Free-space pump laser coupled into polarization maintaining fiber. Rotatable half wave plate. Linear polarizer angled at 45$^\circ$ with respect to the vertical. $45^\circ-$cut $\alpha-$BBO pump displacer. $\alpha-$BBO pump compensator oriented with its extraordinary axis at the vertical. Segmented half wave plates at 0$^\circ$ and 45$^\circ$. PPLN. Longpass dichroic mirror. Mirrored) Segmented half wave plates at 0$^\circ$ and 45$^\circ$. $45^\circ-$cut $\alpha-$BBO SPDC recombiners. $\alpha-$BBO SPDC compensators oriented with their extraordinary axes at the vertical. Longpass filters. Bandpass filter. Rotatable polarizers for polarization correlation measurements. Single photon detectors. To measure the polarization correlations or conduct the polarization state tomography of the full spectrum, the bandpass filter was removed and quarter wave plates were inserted for the necessary measurements.\break}
\label{Figure Set-Up}
\end{figure}
{In the source (Figure \ref{Figure Set-Up}), the pump laser is polarized diagonally with respect to the ordinary axis of the $45^\circ-$cut $\alpha-${BBO} beam displacer (13.009 mm) for it to split into equal orthogonal components 1 mm apart. The components then pass through the first set of $\alpha-${BBO} whose extraordinary and ordinary refractive indices aligns with the fast and slow axes of propagation. This serves as one of three compensators to obtain the desired two-photon state. Upon passing through appropriate half wave plates, Type-0 SPDC is facilitated in the parallel paths in 25 mm of Periodically Poled Lithium Niobate (PPLN) of poling period 6.5~\textmu m. The process generates time-energy entangled photon pairs in accordance with Table \ref{Table: Source Parameters} which gets separated by a dichroic mirror. Finally, each of the resulting parallel paths are recombined by another set of half wave plates and $45^\circ-$cut $\alpha-${BBO} beam displacers (850 nm: 13.362 mm, 1306.7 nm: 13.360 mm) designed for the appropriate wavelengths, and passed through the second set of extraordinary/ordinary, fast/slow axes aligned $\alpha-${BBO} compensators.\break}
\subsection{Phase Compensation}
\begin{figure}[H]
\centering
\includegraphics[width=0.65\textwidth]{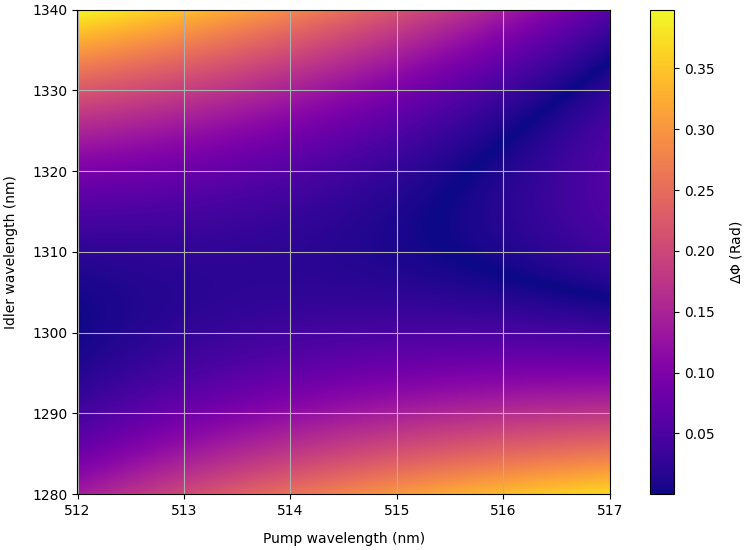}
\caption{Heatmap encompassing with some margin, the full relative phase information in the relevant spectral region of the source. We maintained the phase information in terms of the relative phase with respect to the pump wavelength of 515.52 nm and idler wavelength of 1310 nm. Observed from the perspective of the pump wavelength (X-Axis) and idler wavelength (Y-Axis) whose range corresponds to 512 nm -  517 nm and 1280 nm - 1340 nm respectively.}
\label{Figure 6}
\end{figure}
{We studied the resulting phase of the source for the relevant pump and SPDC wavelengths based on the expected SPDC spectrum determined in Table \ref{Table: Source Parameters}. By utilizing Sellmeier equations\footnote{${n_o}^2$ = $2.7471 + \frac{0.01878}{{\lambda}^2-0.01822} - 0.01354\lambda^2$, ${n_e}^2$ = $2.37153 + \frac{0.01224}{{\lambda}^2-0.01667} - 0.01516\lambda^2$, where $\lambda$ is in $\mu$m} obtained from the manufacturer of our $\alpha-$BBO crystals (AG Optics), we calculated the phase of the arrangement based on Equations \ref{Equation 1}, \ref{Equation 2}, \ref{Equation 3}, \ref{Equation 4} for varying lengths of $\alpha-$BBO compensation crystals, in order to determine solutions with minimal phase variation throughout the relevant wavelengths. We obtained the following solutions for our set-up: 1.57 mm, 2.40 mm \& 2.83 mm for the length of the compensators in the path of the pump, signal and idler photons respectively, which returns a variance of the phase of 0.00713 $rad^2$ unweighted over the region of 512 nm by 517 nm and 1280 nm by 1340 nm, which encompasses the JSA.\break}
\section{Results}
\subsection{Source Spectrum}
\begin{figure}[H]
\centering
\includegraphics[width=0.45\textwidth]{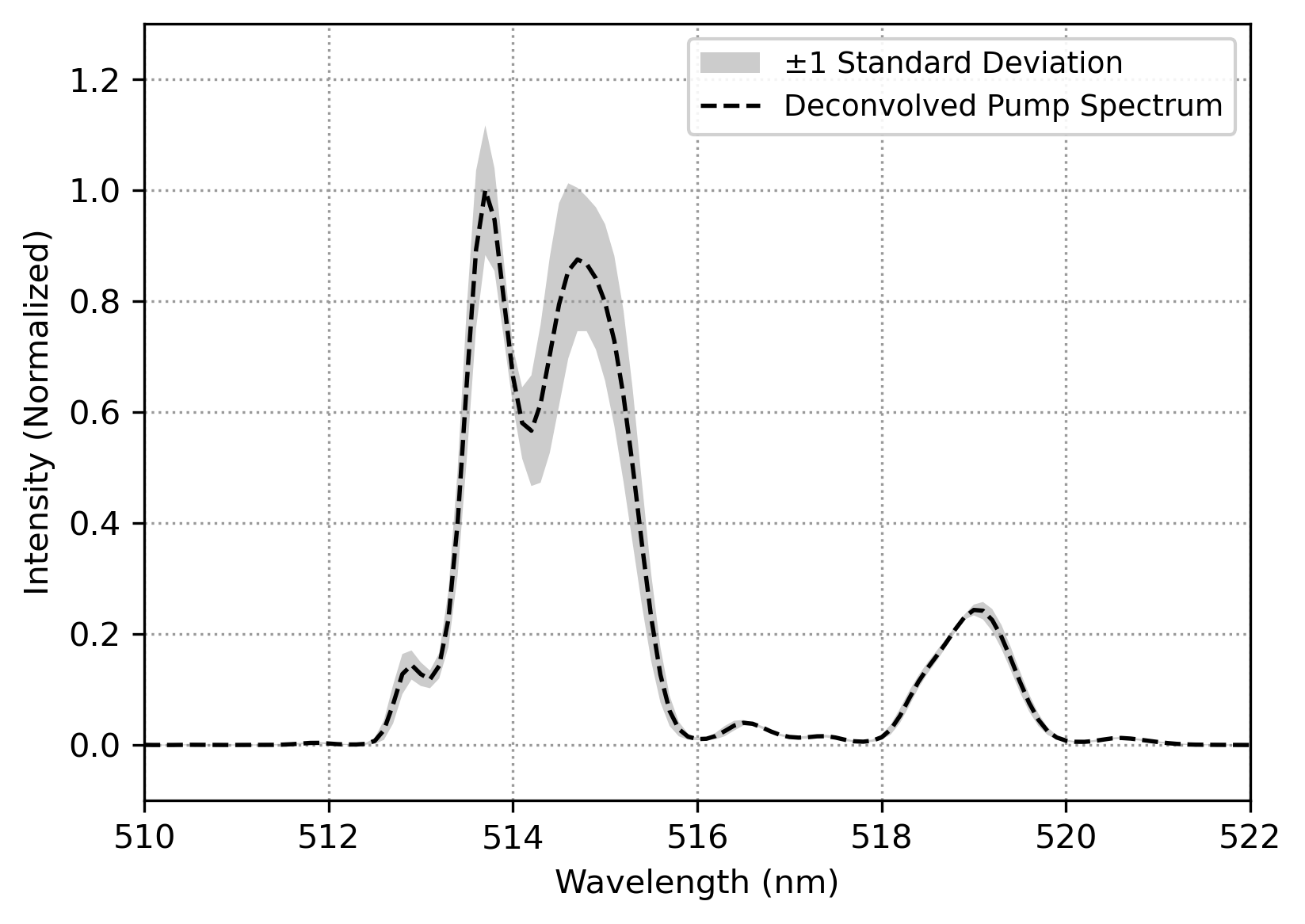}
\caption{Pump spectrum after the polarization maintaining fiber at the operating power, extrapolated by de-convolving the effective spectrum measured by a grating spectrometer with a resolution of 0.45 nm. The spectrum was measured up to 92 loops over a duration of 1 hour. The shaded area represents the $\pm$1 standard deviation of the spectral measurement. The effective bandwidth of the pump laser of 1.95$\pm$0.12 nm is less-than-ideal, with direct implications on the SPDC spectrum.\break} 
\label{Figure Pump Spectrum}
\end{figure}
\begin{figure}[H]
\centering
\includegraphics[width=0.45\textwidth]{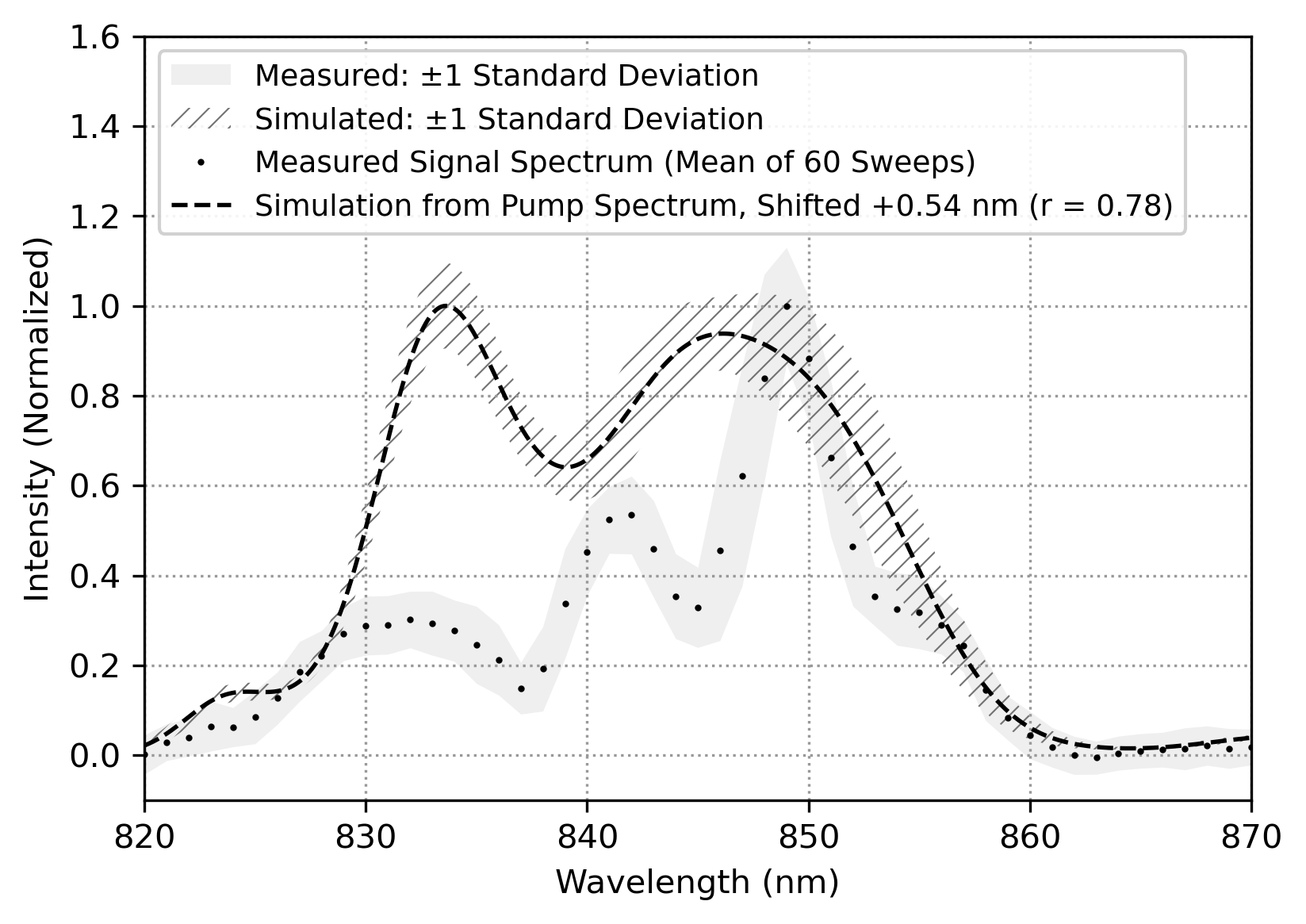}
\includegraphics[width=0.45\textwidth]{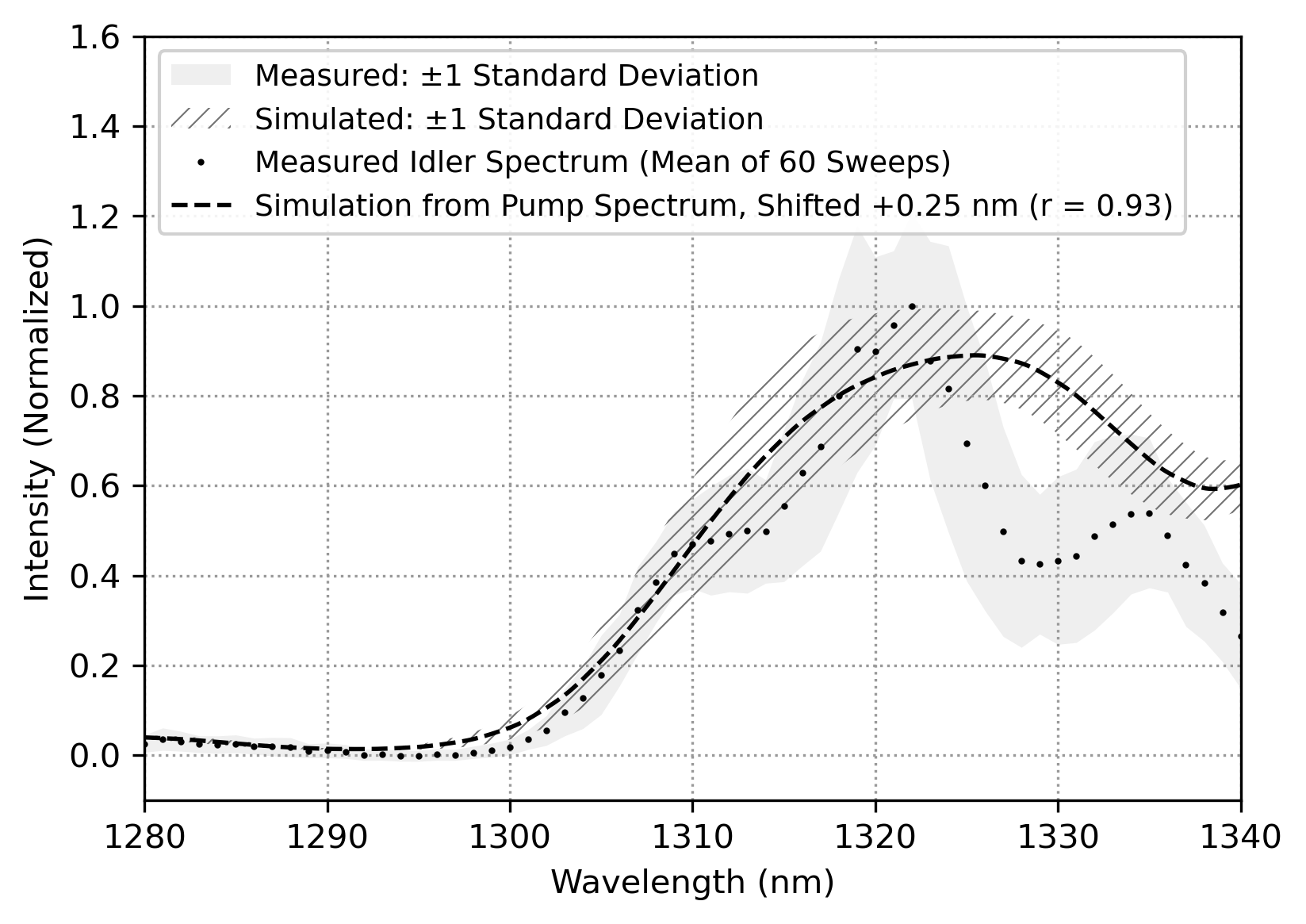}
\caption{SPDC photon spectra with the PPLN crystal at 65$^{\circ}C$. The spectrum was measured over 60 loops over a duration of 1 hour. The shaded area represents the $\pm$1 standard deviation of the spectral measurement. The spectrum was determined from coincidence counts with respect to the sister photon, which greatly reduces sources of noise such as fluorescence or background radiation. Left) Spectrum of the signal photons. Right) Spectrum of the idler photons. The effective bandwidth of the source was found to be at least 13.2$\pm$1.2 nm and 20.1$\pm$0.1 nm respectively.\break}
\label{Figure Spectrum}
\end{figure}
\newpage
\noindent\textbf{Measurement Parameters}
\newline
\newline
{
Figure \ref{Figure Pump Spectrum} shows the pump spectrum extrapolated by deconvolving a spectrum measured from 510 - 525 nm with a grating spectrometer of resolution 0.45 nm (Thorlabs, GR25-0608). Figure \ref{Figure Spectrum} shows the signal and idler photon spectra measured through its pair rate with its sister photon.  For the signal photon, the spectrum was measured from 810 nm - 870 nm with a grating spectrometer of 2.3 nm resolution (Thorlabs, GR25-0608). For the  idler photon, the spectrum was measured from 1280 nm - 1340 nm with    a wavelength and bandwidth-tunable filter set to 1 nm bandwidth (Santec OTF-980). The spectrum was measured at a PPLN temperature of 65$^\circ$C in accordance with the parameter defined in Table \ref{Table: Source Parameters}. The spectrum was also measured at the same pump power (0.2 mW) used in the rest of the experiments.\break}
\newline
\textbf{Source Spectrum measured via Spectrometer and Tunable Filter}
\newline
\newline
{As expected of a pulsed pump, the pump spectrum is broadband and the resulting SPDC spectrum is extremely broadband even in the non-degenerate regime. However, the measured pump spectrum at the operating power (Figure \ref{Figure Pump Spectrum}) appears shifted ($\approx$1.2 nm) with respect to the specified central wavelength and has a FWHM of 1.95$\pm$0.12 nm, considerably broader than both the manufacturer's specification of 1.10 nm and the 0.39 nm transform limit assumed in Table \ref{Table: Source Parameters}. This difference from the specifications is possibly due to self-phase modulation from fiber coupling of the femtosecond pump. 
The pump spectrum has been measured at different pump powers and the measurements provided as part of the supplementary material of this work (Sec.~\ref{sec:supp_pump}). 
The bandwidths in Table \ref{Table: Source Parameters} consequently underestimate the actual SPDC bandwidth. For a meaningful comparison, we therefore re-simulated the expected SPDC spectra using the measured (de-convolved) pump spectrum of Figure \ref{Figure Pump Spectrum} at the crystal temperature of 65$^\circ$C, instead of the manufacturer's specifications.\break 
\newline
The measured spectra generally conform to these simulations (Figure \ref{Figure Spectrum}). After a small relative displacement, their agreement is quantified by Pearson correlation coefficients of r = 0.78 and 0.93 for the signal and idler, respectively. This displacement is equivalent to a 0.54 nm and 0.25 nm translation of the pump spectrum, within the resolution of the pump spectrum measurement. It may also arise from systematic errors in the pump or SPDC spectrum measurements, or from a difference between the set and actual temperatures of the PPLN crystal. The measured spectra also show fluctuations and lower relative intensity than the simulation. Unresolved pump features due to the limited spectrometer resolution and wavelength-dependence on fiber coupling efficiency serve as possible reasons for this difference.\break
\newline
\textbf{Source Spectrum measured via Fiber Dispersion}
\newline
\newline

\begin{figure}[H]
\centering
\includegraphics[width=\textwidth]{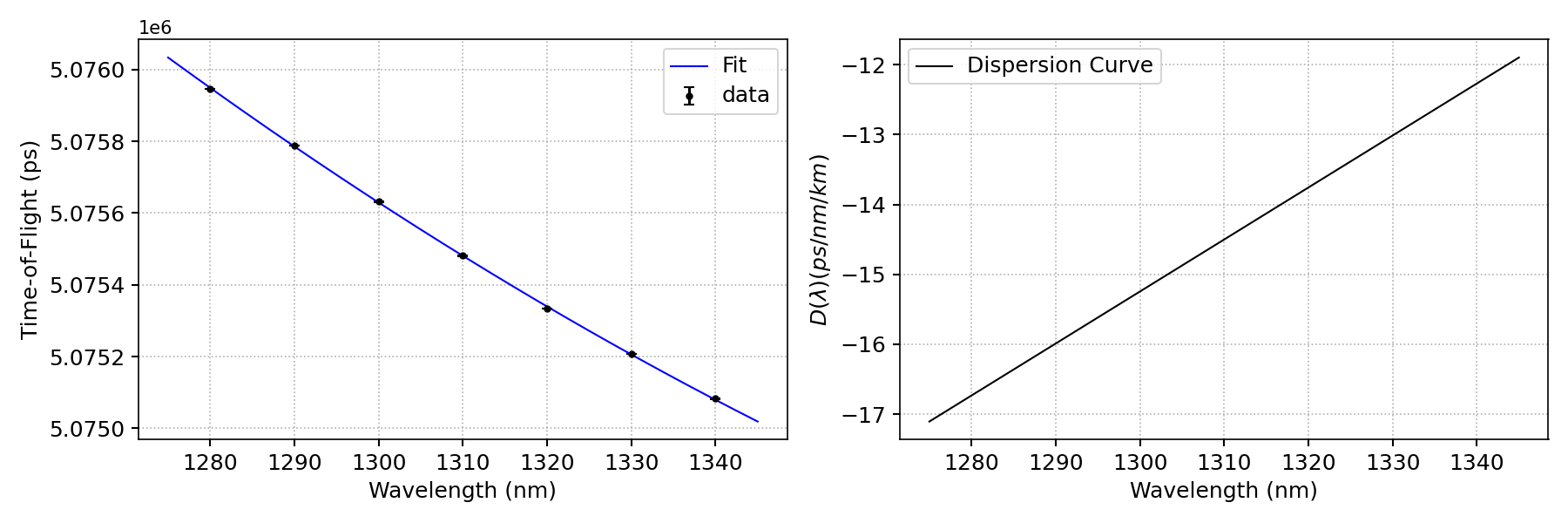}
\caption{Characterization of the 1~km ITU-T G.655 fiber spool. Left) Measured time-of-flight through the fiber at wavelengths from 1280~nm to 1340~nm, fitted with the polynomial $\tau(\lambda) = a + b\lambda + c\lambda^{-1} + d\lambda^{2} + e\lambda^{-2}$. Right) Chromatic dispersion $D(\lambda) = \frac{1}{L}\frac{d\tau}{d\lambda}$ obtained from the fit, giving $|D| = 14.50 \pm 0.07$~ps/nm/km at 1310~nm.\break}
\label{Figure Fiber Spectroscopy Fit}
\end{figure}
\begin{figure}[H]
\centering
\includegraphics[width=\textwidth]{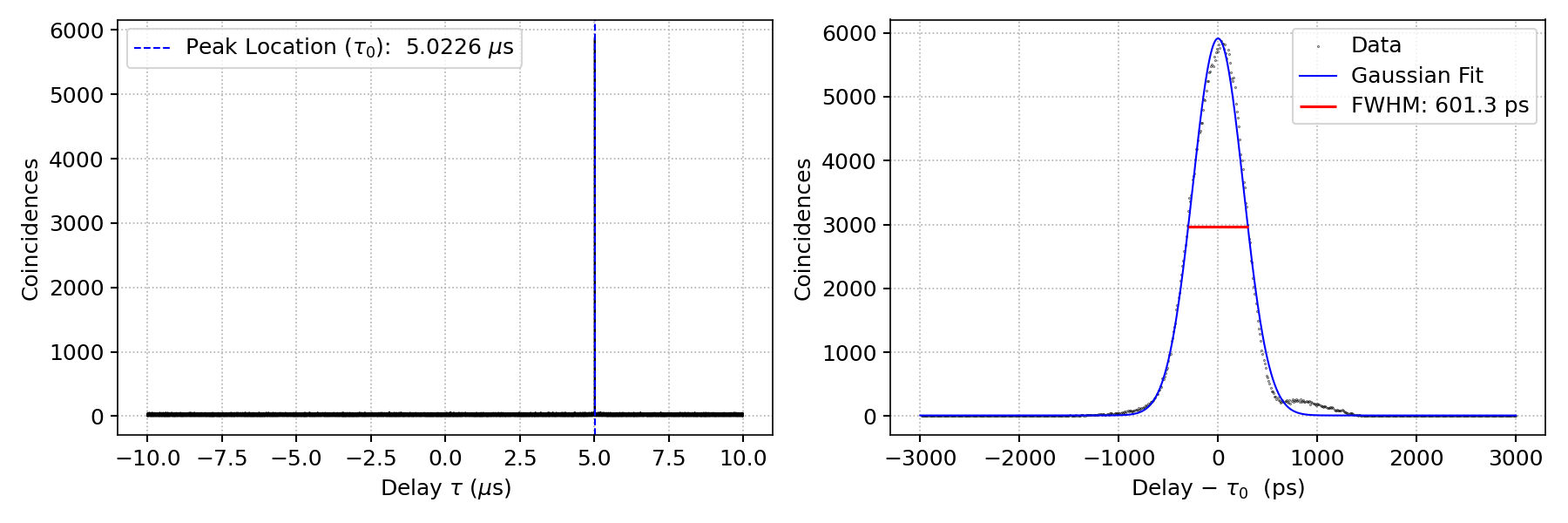}
\caption{Coincidence histogram between the unfiltered signal photons and the unfiltered idler photons after propagation through the 1~km G.655 fiber. Left) Full delay window, showing a single coincidence peak at $\tau_0 = 5.0226~\mu$s. Right) Detail around $\tau_0$ with a Gaussian fit of FWHM $601.3 \pm 0.3$~ps. Deconvolving the $309 \pm 3$~ps timing resolution of the detection system and dividing by the fiber dispersion gives an idler FWHM bandwidth of $35.6 \pm 0.4$~nm. The weak shoulder at positive delay corresponds to idler photons at shorter wavelengths.\break}
\label{Figure Fiber Spectroscopy Results}
\end{figure}
{To better estimate the complete bandwidth of the SPDC photons, we estimate the bandwidth of the idler photon via fiber spectroscopy. We characterized a 1~km spool of ITU-T G.655 optical fiber\textemdash fiber which exhibits strong chromatic dispersion in the O-band compared to standard ITU-T G.652 series fibers \cite{ITU-TG655, ITU-TG652}. By obtaining the time-of-flight through the fiber at various wavelengths, we could fit the results with a polynomial describing the wavelength-dependent group delay of the optical fiber and extract the dispersion curve of the fiber. Consequently, the entire bandwidth of the idler photon can be extrapolated by passing the photon through the fiber and measuring its chromatic dispersion. With an effective resolution of 309$\pm$3 ps from our detection apparatus, we measured a cross correlation width of 601.3$\pm$0.3 ps. Based on the results of the fit, the fiber incurs 14.50$\pm$0.07 ps/nm/km of dispersion and implies an idler photon FWHM bandwidth of 35.6$\pm$0.4 nm.\break
\newpage
\subsection{Tomography \& Polarization Correlations}
\textbf{No spectral filtering}
\begin{figure}[H]
\centering
\includegraphics[width=0.85\textwidth]{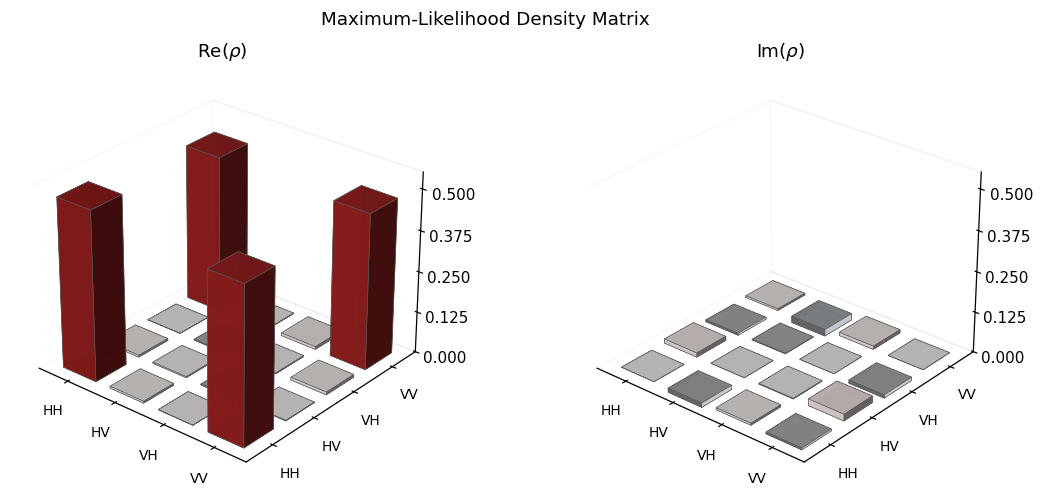}
\caption{Maximum Likelihood Estimate density matrix. This estimate was obtained from coincidence counts between the signal and idler photons in 16 combinations of polarizations. No pump, signal, or idler filtering was implemented in this measurement and no subtraction of accidentals was implemented in this measurement. Coincidence counts over a duration of 1 second was recorded over 60 iterations for each measurement. The uncertainty was determined from Poissonian noise, measurement statistics, and an estimate of an uncertainty of 2.5$^\circ$ in the position of the wave plate axis during calibration.\break}
\label{Tomography Results}
\end{figure}
{To determine the quality of the polarization-entangled photon pair source, we conducted a quantum state tomography measurement and measured the polarization correlations between the signal and idler photons in four polarizer settings for the signal photons (H/V/D/A). No subtraction of accidentals was implemented in any set of measurements and in the first set of measurements, we conducted these measurements without any filtering of the pump, signal or idler photons. Figure \ref{Tomography Results}} shows the tomography results based on a Maximum Likelihood Estimation. The measured state shows a fidelity of 0.978$\pm$0.016 with respect to the $\ket{\Phi^+}$ state that the source was designed to produce.\break} 
\begin{figure}[H]
\centering
\includegraphics[width=0.5\textwidth]{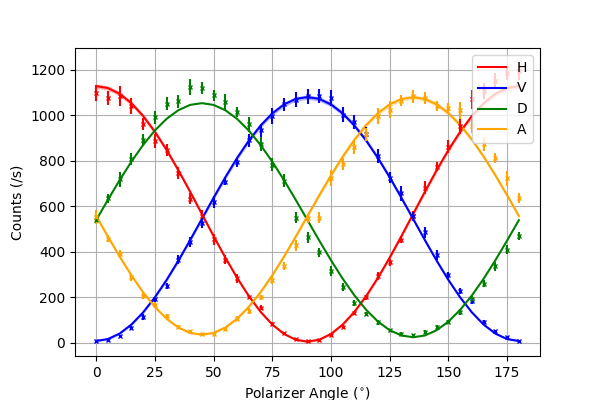}
\caption{Polarization correlations between the signal and idler photons measured at four different polarization states of the signal photon in two mutually unbiased bases. No pump, signal, or idler filtering was implemented in this measurement and no subtraction of accidentals was implemented in this measurement. Measurements were taken in steps of 5 degrees at 20 measurements per step.\break}
\label{Figure Unfiltered Correlations Results}
\end{figure}
Likewise, Figure \ref{Figure Unfiltered Correlations Results} shows the polarization correlations for the unfiltered source between the signal and idler photons in four polarizer settings for the signal photons (H/V/D/A) without subtraction of accidentals. Despite a highly broadband spectrum, the visibility in the H/V basis and D/A basis reaches 98.57 $\pm$ 0.16\% \& 93.62 $\pm$0.28\% respectively. The resulting S parameter of the source was computed from sinusoidal fits to the correlation curves and calculated to be 2.73 $\pm$ 0.03. In both measurements, the results are consistent within errors and imply high quality degree of polarization entanglement. We attribute some loss in performance to the wave plates and polarizers in the analysis optics which were specified for 850~nm and 1310~nm but used for broadband analysis. In addition, some loss in performance can also come from the weaker pump features near 513~nm and 517~nm which lie towards the edges of the compensated region, where the residual relative phase is largest. The pump feature at 519 nm does not contribute to this loss, because photon pairs from this feature are not collected by the source (see Figure~\ref{Figure Fiber Spectroscopy Results}).\break}
\newline
\newpage
\textbf{Mild spectral filtering}
\begin{figure}[H]
\centering
\includegraphics[width=0.5\textwidth]{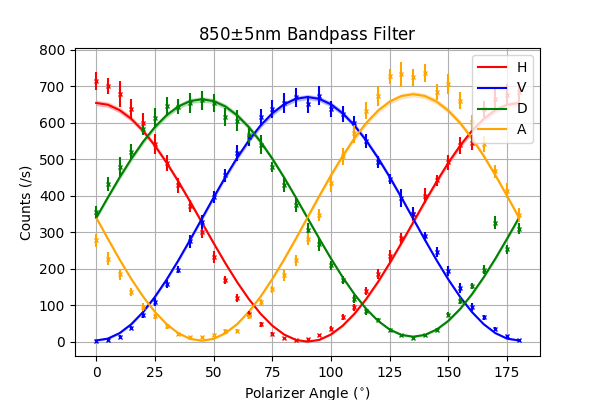}
\caption{Polarization correlations between the signal and idler photons measured at four different polarization states of the signal photon in two mutually unbiased bases. Weak filtering was implemented in the signal with a 850$\pm$5 nm bandpass and no subtraction of accidentals was implemented in this measurement. Measurements were taken in steps of 5 degrees at 20 measurements per step.\break}
\label{Figure Filtered Correlations Results}
\end{figure}
{Figure \ref{Figure Filtered Correlations Results} shows the polarization correlations where the signal photons were filtered with a 850$\pm$5 nm bandpass filter. 
This filter transmits mainly the photon pairs generated by a single pump lobe near 514.8~nm, and rejects those generated by the 513.8~nm lobe and the weaker pump features near 513~nm and 517~nm. The visibility in the H/V basis and D/A basis reaches 99.17 $\pm$ 0.18\% \& 96.80 $\pm$0.21\% respectively. The resulting S parameter of the source was calculated to be 2.79 $\pm$ 0.03. To the best of our knowledge, these results are on par with the highest reported for pulsed operation \cite{Kuo2026,Jin2014}.\break}
\section{Conclusion}
{We experimentally demonstrated broadband ($\approx$ 35.6$\pm$0.4 nm) polarization entanglement based on 0.8 ps pulsed, non-degenerate SPDC in the near-infrared (850 nm) \& telecommunication O-band (1310 nm). 
To our knowledge, this is the first pulsed, highly non-degenerate LDI source. 
We obtained polarization correlations with a CHSH S parameter of 2.73$\pm$0.03 without spectral filters and 2.79$\pm$0.03 with a 850$\pm$5nm bandpass filter to reject photon pairs generated by the weaker pump spectral features, on par with the highest reported for pulsed operation \cite{Kuo2026,Jin2014}.\break}

\section{Funding}
This project is funded by Abu Dhabi's Advanced Technology Research Council.


\section{Disclosures}
Authors declare no conflicts of interest.

\newpage
\bibliographystyle{unsrt}
\bibliography{sample}

\clearpage
\appendix
\section*{Supplementary Material}
\setcounter{section}{0}\setcounter{figure}{0}
\setcounter{table}{0}\setcounter{equation}{0}
\renewcommand{\thesection}{S\arabic{section}}
\renewcommand{\thefigure}{S\arabic{figure}}
\renewcommand{\thetable}{S\arabic{table}}
\renewcommand{\theequation}{S\arabic{equation}}


\section{Survey of pulsed polarization-entangled SPDC sources}\label{sec:supp_survey}

Tables~S1 and~S2 summarize previously reported pulsed sources of polarization-entangled photon pairs. Table~S1 lists the source parameters: pulse duration, central wavelengths, photon bandwidth, filtering and geometry. Table~S2 lists the reported performance: count rate or brightness, two-photon visibility, CHSH $S$, fidelity, and whether accidental coincidences were subtracted.

\medskip\noindent Values are taken from each primary paper, never from papers that cite it, and are given as stated. Count rates are labelled detected or inferred as in the source, and values read from a figure rather than the text are marked ``from Fig.''. Values that are not explicitly stated are marked n.s. No value was derived or recalculated for the cited sources. Pulse durations were written in terms of femtoseconds. Where a paper reports both continuous-wave and pulsed data, the pulsed data are listed; a continuous-wave value appears only where no pulsed value is stated, and is labelled CW.

\medskip\noindent The list is not exhaustive. Several criteria were implemented for this survey. A paper is included if it meets all of the following:
\begin{itemize}[leftmargin=*,itemsep=2pt]
  \item The paper states that the reported entanglement data were taken with a pulsed pump. Continuous-wave sources, and sources for which pulsed operation is only implied, are excluded.
  \item The entanglement is in polarization. Time-bin and energy--time entanglement are excluded.
  \item The photon pairs are generated by $\chi^{(2)}$ spontaneous parametric down-conversion (SPDC), including SPDC pumped by a second harmonic generated in the same device (cascaded $\chi^{(2)}$). $\chi^{(3)}$ four-wave mixing is excluded.
  \item The paper reports at least one two-photon figure of merit (visibility, fidelity or CHSH $S$) for a maximally entangled Bell state; a tangle or concurrence alone is not sufficient. This holds whatever the paper's end goal. A multiphoton experiment is included if it reports such a figure of merit for its pair source. It is excluded if it does not.
  \item No restriction is placed on wavelength, publication year, nonlinear crystal, geometry, or performance. The search concentrated on the last 10 years, but earlier work was included wherever it was found.
  \item Published articles and preprints are both included. Unless a source is marked, its values were read from the published article. Sources marked (arXiv) had their values read from the arXiv version instead but could correspond to the publication.
\end{itemize}

\noindent Tables~S1 and~S2 also list, separately, a selection of sources that fall outside these criteria but share features closely with this work: a beam-displacer interferometer, widely non-degenerate signal and idler wavelengths, or a pulsed pump. They are included only as close points of comparison, and the selection is not a complete list of sources outside the criteria. They are grouped as follows:
\begin{itemize}[leftmargin=*,itemsep=2pt]
  \item Beam-displacer sources with a continuous-wave pump: Lohrmann \textit{et al.}\ 2020 (degenerate); Shen \textit{et al.}\ 2022, Hong \textit{et al.}\ 2024 and Oh \& Jennewein 2024 (non-degenerate).
  \item Non-degenerate sources with a continuous-wave pump, other geometries: Stuart \textit{et al.}\ 2013 (headline metrics are continuous-wave; the pulsed data report tangle only).
  \item Other reasons: Herrmann \textit{et al.}\ 2013 (pulsed operation for the entanglement data is implied, not stated); Lee \textit{et al.}\ 2021 ($\chi^{(3)}$ four-wave mixing).
\end{itemize}

\medskip\noindent Values in \textbf{bold} in Tables~S1 and~S2 are the figures of merit used for comparison with this work.

\medskip\noindent The literature search for this survey was carried out from 16 December 2026 to 21 December 2026.

\clearpage
\newgeometry{margin=1.0cm}
\begin{landscape}
\pagestyle{empty}
\footnotesize
\setlength{\tabcolsep}{3pt}
\renewcommand{\arraystretch}{1.12}
\noindent\begin{minipage}{\linewidth}\centering
\adjustbox{max width=\linewidth, max totalheight=0.82\textheight}{%
\begin{tabular}{lw{c}{95pt}w{c}{120pt}w{c}{125pt}w{c}{144pt}w{c}{170pt}}
\toprule
\rowcolor{black}\multicolumn{6}{c}{\color{white}Table S1. Survey of Pulsed Polarization-Entangled SPDC Sources: Source Parameters} \\
\rowcolor{black}\color{white}Source & \color{white}\stk{Pulse\\Duration (fs)} & \color{white}\stk{Central\\Wavelength(s) (nm)} & \color{white}\stk{Photon\\Bandwidth (nm)} & \color{white}\stk{Filtering\\(nm)} & \color{white}Geometry \\
\midrule
\multicolumn{6}{c}{This Work} \\
\rowcolor{rowgray}This work & 800 & 850 / 1310 & 18.8 (sig, inferred), $35.6 \pm 0.4$ (idl) & \stk{10 (signal only) /\\unfiltered} & LDI, $\alpha$-BBO displacers \\
\midrule
\stk{Kim \textit{et al.} 2001$^{a}$~\citeS{Kim2001interferometric}\\(arXiv)} & \stk{170\\(type-II part)} & 800 & 3 & 10 / 40 & Type-II BBO, interferometric \\
\rowcolor{rowgray}\stk{Kim, Kulik \& Shih 2001$^{b}$~\citeS{Kim2001bell}\\(arXiv)} & \stk{80\\($\sigma$; FWHM/rms n.s.)} & 730 / 885 & $\sim$13 & 10 & Type-I BBO, crossed two-crystal \\
\stk{Nambu \textit{et al.} 2002~\citeS{Nambu2002}\\(arXiv)} & $\sim$153 & 532 & {\boldmath\bfseries $\sim$40} & 8 / {\boldmath\bfseries 40} & Type-I BBO, cascaded two-crystal \\
\rowcolor{rowgray}\stk{Hodelin \textit{et al.} 2006~\citeS{Hodelin2006}\\(arXiv)} & 200 & 780 & n.s. & edgepass only / 5 & Type-II BBO, double-pass \\
\stk{Kuzucu \& Wong 2008~\citeS{Kuzucu2008}\\(arXiv)} & $\sim$50,000 & 780.7 & n.s. & 0.15 (IF) & Sagnac, PPKTP \\
\rowcolor{rowgray}Lim \textit{et al.} 2008a~\citeS{Lim2008} & $\sim$300 & 1542 / 1562 & n.s. & 9 / 9 & PPLN waveguide, fiber loop \\
Lim \textit{et al.} 2008b~\citeS{Lim2008b} & n.s. & \stk{1537.2 / 1567.1\\(Ch.~27)} & n.s. & \stk{0.5\\(60 GHz, tunable)} & \stk{Type-0 PPLN waveguide (1 mm),\\fiber loop} \\
\rowcolor{rowgray}Fiorentino \& Beausoleil 2008~\citeS{Fiorentino2008} & $\sim$50,000 & 805 / 815 & n.s. & \stk{n.s.\ (narrow-band\\interference filter)$^{e}$} & \stk{Beam-displacer MZI ($\alpha$-BBO),\\PPKTP, type-I} \\
\stk{Poh \textit{et al.} 2009~\citeS{Poh2009}\\(arXiv)} & n.s. & 780 & 10.7 / 8.3 (H / V) & unfiltered & \stk{Type-II BBO,\\spectral compensation} \\
\rowcolor{rowgray}Rangarajan \textit{et al.} 2009~\citeS{Rangarajan2009} & 90 & 810 & n.s. & 10 & Type-I BBO / BiBO, two-crystal \\
\stk{Evans \textit{et al.} 2010~\citeS{Evans2010}\\(arXiv)} & \stk{1300 / 1900\\(Fig.~5)} & 1552 & n.s. & long-pass only & \stk{LDI, calcite displacers,\\GVM-PPKTP} \\
\rowcolor{rowgray}Arahira \textit{et al.} 2011~\citeS{Arahira2011} & 60,000 & 1538.8 / 1558.66 & \stk{$\sim$36\\(HWHM, CW pump)} & \stk{0.78 / 0.86\\(3-dB)} & \stk{PMF Sagnac loop, PPLN ridge\\waveguide (60 mm), c-SHG/SPDC} \\
Arahira \textit{et al.} 2012~\citeS{Arahira2012} & 120,000 & 1538.8 / 1558.66 & \stk{$>$30\\(before filtering)} & \stk{0.65 / 0.65\\(3-dB)} & \stk{PMF Sagnac loop, PPLN ridge\\waveguide (60 mm), c-SHG/SPDC} \\
\rowcolor{rowgray}Predojevi\'c \textit{et al.} 2012~\citeS{Predojevic2012} & 2000 & 808 & 1.79 / 2.67 & color glass only & Sagnac, PPKTP \\
\stk{Scheidl \textit{et al.} 2014~\citeS{Scheidl2014}\\(arXiv)} & 150 & 760 / 810 & n.s. & 3 & Crossed-crystal type-II PPKTP \\
\rowcolor{rowgray}Jin \textit{et al.} 2014~\citeS{jin2014S} & $\sim$2000 & 1584 & $\sim$1.2 (simulated) & long-pass only & Sagnac, GVM-PPKTP \\
\stk{Bruno \textit{et al.} 2014~\citeS{Bruno2014}\\(arXiv)} & 2000 & 1560 & n.s. & \stk{0.2 (FBG) / 0.2,\\or 0.2 (FBG) / unfiltered} & \stk{Bulk type-II PPLN (2 cm), collinear;\\FBG frequency split} \\
\rowcolor{rowgray}Weston \textit{et al.} 2016~\citeS{Weston2016} & $\sim$170 & 1570 & $\sim$15 & 50 / 8 & PBS Sagnac, GVM-PPKTP \\
\stk{Wang \textit{et al.} 2016~\citeS{Wang2016}\\(arXiv)} & 150 & 788 & 5.2 / 10.3 (e / o) & 3 (e) / 8 (o) & Type-II BBO, beamlike sandwich \\
\rowcolor{rowgray}Sansoni \textit{et al.} 2017~\citeS{Sansoni2017} & n.s. & 1554.44 & n.s. & 0.25 (FBG) & \stk{Ti:PPLN two-waveguide chip,\\type-II} \\
\bottomrule
\end{tabular}}
\par\vspace{3pt}{\scriptsize\raggedright Continued on next page. n.s.\ = not explicitly stated in the source; $\pm$\,n.s.\ = no uncertainty stated. \textbf{Bold} = figures of merit for comparison with this work.\par}
\end{minipage}
\clearpage
\noindent\begin{minipage}{\linewidth}\centering
\adjustbox{max width=\linewidth, max totalheight=0.82\textheight}{%
\begin{tabular}{lw{c}{95pt}w{c}{120pt}w{c}{125pt}w{c}{144pt}w{c}{170pt}}
\toprule
\rowcolor{black}\multicolumn{6}{c}{\color{white}Table S1. Survey of Pulsed Polarization-Entangled SPDC Sources: Source Parameters (continued)} \\
\rowcolor{black}\color{white}Source & \color{white}\stk{Pulse\\Duration (fs)} & \color{white}\stk{Central\\Wavelength(s) (nm)} & \color{white}\stk{Photon\\Bandwidth (nm)} & \color{white}\stk{Filtering\\(nm)} & \color{white}Geometry \\
\midrule
\stk{Schlager \textit{et al.} 2017~\citeS{Schlager2017}\\(arXiv)} & n.s. & 1535.2 & n.s. & 40 & \stk{AlGaAs Bragg-reflection\\waveguide, type-II} \\
\rowcolor{rowgray}Meyer-Scott \textit{et al.} 2018~\citeS{MeyerScott2018} & n.s. & \stk{1550 (design)\\(pump 770)} & n.s. & 3 / 12$^{j}$ & PPKTP waveguide in Sagnac \\
Kim \textit{et al.} 2019~\citeS{Kim2019} & 3500 & 1550 & $\sim$132 & \stk{CWDM\\(18-nm bandwidth)} & \stk{Sagnac, type-0 PPLN\\(non-collinear)} \\
\rowcolor{rowgray}\stk{Shukhin \textit{et al.} 2025~\citeS{Shukhin2025}\\(arXiv)} & $\sim$90 & 1548 / 1572 & 13 per lobe & \stk{long-pass (950 nm cut-on)\\+ fiber add-drop filter} & Domain-engineered KTP, single-pass \\
\stk{Grayson \textit{et al.} 2026~\citeS{Grayson2026S}\\(arXiv)} & $1370 \pm 20$ & 1550 & 1.69 / 1.78 & \stk{unfiltered\\(apodized crystal)} & \stk{Beam-displacer MZI,\\apodized PPKTP, type-II} \\
\rowcolor{rowgray}Kuo \textit{et al.} 2026~\citeS{Kuo2026S} & 1600 & 1530.5 / 1569.8 & 1.0 & 10 (signal only) & \stk{Domain-engineered aPPKTP,\\single-pass} \\
\midrule
\multicolumn{6}{c}{Outside the Survey Criteria} \\
\multicolumn{6}{l}{\textit{Beam displacer, CW pump}} \\
\stk{Lohrmann \textit{et al.} 2020~\citeS{Lohrmann2020}\\(arXiv)} & CW$^{k}$ & \stk{760--870 (broadband pump)\\810 (narrowband, degenerate)} & \stk{$\sim$100 (broadband pump)\\14 (narrowband, degenerate)} & n.s. & \stk{LDI, BBO displacers,\\PPKTP (10 mm), type-0} \\
\rowcolor{rowgray}\stk{Shen \textit{et al.} 2022~\citeS{Shen2022}\\(arXiv)} & CW$^{k}$ & 586 / 1310 & \stk{n.s. / $\sim$0.7\\(deconvolved; 0.84 measured)} & \stk{20 (band-pass) /\\long-pass only (1200 nm cut-on)} & \stk{Beam displacers (3 $\alpha$-BBO),\\PPKTP (20 mm), type-0} \\
\stk{Hong \textit{et al.} 2024~\citeS{Hong2024}\\(arXiv)} & CW & {\boldmath\bfseries 548.2 / 1550} & n.s. & \stk{band-pass\\548 $\pm$ 6 / 1550 $\pm$ 3} & \stk{Beam displacers ($\alpha$-BBO),\\crossed PPKTP (2 mm), type-0} \\
\rowcolor{rowgray}\stk{Oh \& Jennewein 2024~\citeS{Oh2024}\\(arXiv)} & CW & 790.8 / 1550 & n.s. & \stk{long-pass + band-pass\\(widths n.s.)} & \stk{$\alpha$-BBO displacers (39.4 mm) in Sagnac,\\two PPLN (10 mm), type-0} \\
\multicolumn{6}{l}{\textit{Non-degenerate, CW pump, other geometries}} \\
\stk{Stuart \textit{et al.} 2013~\citeS{Stuart2013}\\(arXiv)} & n.s.$^{c}$ & 810 / 1550 & n.s. & n.s. & Sagnac, two-crystal PPLN \\
\multicolumn{6}{l}{\textit{Other reasons (see first page)}} \\
Herrmann \textit{et al.} 2013~\citeS{Herrmann2013} & $2\times10^{8}$ (200 ns)$^{d}$ & 1551 / 1571 & $\sim$0.7 & \stk{13 (cWDM),\\0.5 (FBG, one arm)} & \stk{Ti:PPLN waveguide, interlaced\\bi-periodic poling, type-II} \\
\rowcolor{rowgray}\stk{Lee \textit{et al.} 2021~\citeS{Lee2021}\\(arXiv)} & 3000 & 764 / 1221 & 0.8 / 2.0 & \stk{n.s.\ (signal/idler)\\10 nm pump BPF at 940 nm} & \stk{PMF Sagnac + MZI,\\$\chi^{(3)}$ SFWM} \\
\bottomrule
\end{tabular}}
\par\vspace{3pt}{\scriptsize\raggedright n.s.\ = not explicitly stated in the source; $\pm$\,n.s.\ = no uncertainty stated. \textbf{Bold} = figures of merit for comparison with this work.\\ Photon bandwidth = intrinsic (unfiltered) emission bandwidth, FWHM unless a span is given; filtering = spectral filters applied in the quality measurement.\\ Weston \textit{et al.}\ is a PBS Sagnac, not a beam-displacer source.\\ $^{a}$PRA 63, 062301; values are for the type-II experiment (the type-I experiment in the same paper used 82 MHz and a 200 fs FWHM). $^{b}$PRA 63, 060301(R), the earliest pulsed non-degenerate polarization Bell-state source found. $^{c}$Pulsed pump used only for tangle-vs-temperature data; headline metrics are CW. $^{d}$200 ns pump pulses gated by an acousto-optic modulator, stated for the PDC characterization; pulsed operation for the entanglement data is implied (Fig.~7), not stated. $^{e}$The filter for the pulsed run is described only as narrow-band; 1 nm FWHM (at 800 nm) is stated for the CW run of the same setup. $^{j}$Filters named by part number (NIR01-1550/3, FBH1550-12) in Sec.~3.1; the Fig.~3 caption gives 8 and 12 nm FWHM. $^{k}$Continuous-wave operation is not stated explicitly. Lohrmann \textit{et al.}\ describe a ``broadband, free running laser diode'' (a narrowband laser diode for the degenerate run); Shen \textit{et al.}\ describe a ``grating-stabilized diode laser''.\\ (arXiv) = values read from the arXiv version, not the published article.\\ Not exhaustive: see the survey criteria on the first page of this appendix.\par}
\end{minipage}
\clearpage
\noindent\begin{minipage}{\linewidth}\centering
\adjustbox{max width=\linewidth, max totalheight=0.82\textheight}{%
\begin{tabular}{lw{c}{164pt}w{c}{170pt}w{c}{88pt}w{c}{148pt}w{c}{84pt}}
\toprule
\rowcolor{black}\multicolumn{6}{c}{\color{white}Table S2. Survey of Pulsed Polarization-Entangled SPDC Sources: Performance} \\
\rowcolor{black}\color{white}Source & \color{white}\stk{Count Rate /\\Brightness} & \color{white}\stk{Visibility\\(H/V, D/A)} & \color{white}$S$ & \color{white}Fidelity & \color{white}\stk{Accidentals\\Subtracted} \\
\midrule
\multicolumn{6}{c}{This Work} \\
\rowcolor{rowgray}This work & \crt{700 c/s (10 nm, signal), 1000 c/s (unfiltered), detected\strut\\\strut pump power 0.2 mW\strut\\\strut pairs/pulse $\approx$ 0.015$^{l}$ (rep.\ rate 80 MHz)} & \stk{H/V $98.57 \pm 0.16$\%, D/A $93.62 \pm 0.28$\%\\(unfiltered)\\H/V $99.17 \pm 0.18$\%, D/A $96.80 \pm 0.21$\%\\(10 nm, signal)} & \stk{$2.73 \pm 0.03$\\(unfiltered)\\$2.79 \pm 0.03$\\(10 nm, signal)} & $0.978 \pm 0.016$ (unfiltered) & No \\
\midrule
\stk{Kim \textit{et al.} 2001$^{a}$~\citeS{Kim2001interferometric}\\(arXiv)} & \crt{counts/s n.s.\strut\\\strut pump power $\approx$10 mW per arm\strut\\\strut pairs/pulse n.s. (90 MHz)} & \stk{D/A $\approx$75\% $\pm$\,n.s. (10 nm)\\D/A 76\% mean $\pm$\,n.s. (40 nm)} & n.s. & n.s. & n.s. \\
\rowcolor{rowgray}\stk{Kim, Kulik \& Shih 2001$^{b}$~\citeS{Kim2001bell}\\(arXiv)} & \crt{counts/s n.s.\strut\\\strut pump power n.s.\strut\\\strut pairs/pulse n.s. (rep.\ rate n.s.)} & \stk{92\% $\pm$\,n.s.\\(basis n.s.)} & n.s. & n.s. & n.s. \\
\stk{Nambu \textit{et al.} 2002~\citeS{Nambu2002}\\(arXiv)} & \crt{450 c/s (8 nm), 2700 c/s (40 nm), detected\strut\\\strut pump power $\approx$150 mW (UV pump or Ti:Sa; unclear)\strut\\\strut pairs/pulse n.s. (82 MHz)} & \stk{$0.92 \pm 0.02$ (8 nm)\\0.90 $\pm$\,n.s. (40 nm)\\(basis n.s.)} & n.s. & n.s. & \stk{No (8 nm)\\Yes (40 nm)} \\
\rowcolor{rowgray}\stk{Hodelin \textit{et al.} 2006~\citeS{Hodelin2006}\\(arXiv)} & \crt{855 c/s (edgepass), 519 c/s (5 nm), detected\strut\\\strut pump power n.s.\strut\\\strut pairs/pulse n.s. (82 MHz)} & \stk{R/L $95.6 \pm 0.45$\% (edgepass)\\D/A $98.1 \pm 0.15$\% (5 nm)} & n.s. & n.s. & n.s. \\
\stk{Kuzucu \& Wong 2008~\citeS{Kuzucu2008}\\(arXiv)} & \crt{$\sim$110,000 pairs/s (detected)\strut\\\strut pump power $\sim$70 mW\strut\\\strut pairs/pulse 0.01 (inferred, $\sim$1 mW) (31.1 MHz)} & \stk{H/V $99.79 \pm 0.38$\%\\D/A $98.11 \pm 1.16$\%\\(0.1 mW)} & \stk{$2.739 \pm 0.119$\\($\sim$70\,$\mu$W)} & 0.9885 $\pm$\,n.s. & No (Fig.\ 2) \\
\rowcolor{rowgray}Lim \textit{et al.} 2008a~\citeS{Lim2008} & \crt{up to $\sim$400 c/s (HH, Fig.~4), detected\strut\\\strut pump power n.s.\strut\\\strut pairs/pulse $\sim$0.18 (Fig.~4), 0.019 (tomography) (73 MHz, Fig.~1)} & \stk{n.s.\\(H/V plotted only;\\D/A within 2.1\%)} & n.s. & \stk{0.968 $\pm$\,n.s. raw\\0.979 $\pm$\,n.s. dark-count subtr.\\(0.019 pairs/pulse)} & Both \\
Lim \textit{et al.} 2008b~\citeS{Lim2008b} & \crt{counts/s n.s.\strut\\\strut pump power n.s.\strut\\\strut pairs/pulse $\sim$0.04--0.76 (from Fig.~4) (rep.\ rate n.s.)} & \stk{H/V $\sim$0.90 $\pm$\,n.s.\\(from Fig.~4a, $\sim$0.04 pairs/pulse)} & n.s. & \stk{$\sim$0.88 $\pm$\,n.s. (from Fig.~4b,\\$\sim$0.05 pairs/pulse);\\$\sim$0.84--0.87 across channels\\(from Fig.~5)} & No (included) \\
\rowcolor{rowgray}$\vcenter{\hbox{\shortstack[l]{\strut Fiorentino \&\\Beausoleil 2008~\citeS{Fiorentino2008}\strut}}}$ & \crt{250, n.s.$^{f}$\strut\\\strut pump power n.s.\strut\\\strut pairs/pulse n.s. (40 MHz)} & \stk{H/V $98 \pm 1$\%, D/A $81 \pm 1$\%\\(signal analyzer at 0$^{\circ}$ / 45$^{\circ}$)} & $2.54 \pm 0.01$ & n.s. & n.s. \\
\stk{Poh \textit{et al.} 2009~\citeS{Poh2009}\\(arXiv)} & \crt{105,480 c/s (detected)\strut\\\strut pump power 900 mW (mean)\strut\\\strut pairs/pulse n.s. (76 MHz)} & \stk{H/V $90.0 \pm 0.4$\%, D/A $86.8 \pm 0.4$\%\\4-photon corr.: H/V $95.1 \pm 0.5$\% -- $100.8 \pm 0.5$\%,\\D/A $92.0 \pm 0.4$\% -- $97.9 \pm 0.5$\%} & n.s. & n.s. & \stk{No (4-photon\\emission corr.\ only)} \\
\rowcolor{rowgray}Rangarajan \textit{et al.} 2009~\citeS{Rangarajan2009} & \crt{n.s. (pulsed); CW: 5400 (BBO), 13400 (BiBO) c/mW/s\strut\\\strut pump power n.s.\strut\\\strut pairs/pulse n.s. (rep.\ rate n.s.)} & n.s. & n.s. & \stk{$0.99 \pm 0.02$ (full comp., Fig.~5a)\\0.989 $\pm$\,n.s. (temporal only)} & n.s. \\
\stk{Evans \textit{et al.} 2010~\citeS{Evans2010}\\(arXiv)} & \crt{123,000 pairs/s/mW (inferred)\strut\\\strut pump power 16 mW (visibility), 25 mW (JSI)\strut\\\strut pairs/pulse n.s. (76 MHz)} & \stk{D/A $94.7 \pm 1.1$\%\\(16 mW)} & n.s. & n.s. & Net \\
\bottomrule
\end{tabular}}
\par\vspace{3pt}{\scriptsize\raggedright Continued on next page. n.s.\ = not explicitly stated in the source; $\pm$\,n.s.\ = no uncertainty stated. \textbf{Bold} = figures of merit for comparison with this work.\\ $^{l}$The brightness of the source was not optimized for this experiment; the pairs-per-pulse value is stated in this supplementary material for completeness.\par}
\end{minipage}
\clearpage
\noindent\begin{minipage}{\linewidth}\centering
\adjustbox{max width=\linewidth, max totalheight=0.82\textheight}{%
\begin{tabular}{lw{c}{164pt}w{c}{170pt}w{c}{88pt}w{c}{148pt}w{c}{84pt}}
\toprule
\rowcolor{black}\multicolumn{6}{c}{\color{white}Table S2. Survey of Pulsed Polarization-Entangled SPDC Sources: Performance (continued)} \\
\rowcolor{black}\color{white}Source & \color{white}\stk{Count Rate /\\Brightness} & \color{white}\stk{Visibility\\(H/V, D/A)} & \color{white}$S$ & \color{white}Fidelity & \color{white}\stk{Accidentals\\Subtracted} \\
\midrule
\rowcolor{rowgray}Arahira \textit{et al.} 2011~\citeS{Arahira2011} & \crt{$\sim$50 c/s peak coinc. (detected)\strut\\\strut pump power $\approx -6.5$ dBm (coupled)\strut\\\strut pairs/pulse $\approx$0.001 (estimated) (1 GHz)} & \stk{H/V 99.6\%, {\boldmath\bfseries D/A 98.7\%} $\pm$\,n.s.\\(raw)} & n.s. & n.s. & No (raw) \\
Arahira \textit{et al.} 2012~\citeS{Arahira2012} & \crt{$\sim$170 c/s peak coinc. (detected)\strut\\\strut pump power $\approx -5.5$ dBm per facet ($-2.5$ dBm total)\strut\\\strut pairs/pulse $\approx$0.04 (estimated) (240 MHz)} & \stk{H/V $95.82 \pm 0.22$\%, D/A $95.90 \pm 0.43$\%\\(raw, from fits)} & $2.705 \pm 0.012$ & \stk{$\approx$97.06\% $\pm$\,n.s.\\(purity $\approx$94.43\%)} & No (raw) \\
\rowcolor{rowgray}Predojevi\'c \textit{et al.} 2012~\citeS{Predojevic2012} & \crt{39,700 pairs/s/mW (measured total brightness)\strut\\\strut pump power n.s. (rate given per mW); visibility at 300 $\mu$W\strut\\\strut pairs/pulse n.s. (76 MHz)} & \stk{Raw: H/V 99.5(4)\%, {\boldmath\bfseries D/A 98.40(9)\%}\\Subtr.: H/V 99.88(3)\%, {\boldmath\bfseries D/A 98.70(9)\%}\\(300\,$\mu$W)} & n.s. & \stk{0.981(7) raw\\0.982(7) subtr.} & \stk{Both\\(2 c/s subtracted)} \\
\stk{Scheidl \textit{et al.} 2014~\citeS{Scheidl2014}\\(arXiv)} & \crt{$\sim$15,000 c/s (detected, 3 nm filters)\strut\\\strut pump power 30 mW\strut\\\strut pairs/pulse n.s. (76 MHz)} & D/A $96.0 \pm 0.2$\% & $2.712 \pm 0.007$ & $0.958 \pm 0.002$ & n.s. \\
\rowcolor{rowgray}Jin \textit{et al.} 2014~\citeS{jin2014S} & \crt{10 kcps with polarizers, 20 kcps without (detected)\strut\\\strut pump power 10 mW\strut\\\strut pairs/pulse n.s.; mean photon no.\ 0.014 (76 MHz)} & \stk{Raw: H/V 95.5--98.0\%, D/A 95.0--95.3\%\\Subtr.: H/V 96.5--99.1\%, D/A 96.3--96.5\%\\($\psi^{\pm}$, 10 mW, $\pm$\,n.s.)} & \stk{$2.72 \pm 0.003$ raw ($\psi^-$)\\$2.76 \pm 0.001$ subtr.\ ($\psi^+$)} & \stk{0.973 $\pm$ 0.0002 / 0.968 $\pm$ 0.001 raw\\0.981 $\pm$ 0.0002 / 0.980 $\pm$ 0.001 subtr.\\($\psi^-$ / $\psi^+$)} & \stk{Both (background\\subtr.; raw given)} \\
\stk{Bruno \textit{et al.} 2014~\citeS{Bruno2014}\\(arXiv)} & \crt{counts/s n.s.\strut\\\strut pump power n.s.\strut\\\strut pairs/pulse 0.01 (pair creation prob., Fig.~4) (76 MHz)} & \stk{With 2nd filter: H 98.9(5.3)\%, V 99.1(4.8)\%,\\D 98.0(3.6)\%, A 98.3(3.3)\%$^{g}$\\Without: H 98.9(3.7)\%, V 96.5(2.7)\%,\\D 78.0(2.2)\%, A 74.5(3.1)\%} & \stk{2.79(17) (with)\\2.46(12) (without)} & n.s. & n.s. \\
\rowcolor{rowgray}Weston \textit{et al.} 2016~\citeS{Weston2016} & \crt{45,600 c/s (90 $\mu$m), 32,900 c/s (100 $\mu$m), detected\strut\\\strut pump power 80 mW\strut\\\strut pairs/pulse $\sim$0.0028, $\sim$0.0015 (81 MHz)} & n.s. & n.s. & \stk{$0.979 \pm 0.001$ (50 nm) /\\{\boldmath\bfseries $0.990 \pm 0.002$ (8 nm)}} & \stk{n.s.\\(HOM: no subtraction)} \\
\stk{Wang \textit{et al.} 2016~\citeS{Wang2016}\\(arXiv)} & \crt{$1.2\times10^{6}$ c/s (3+8 nm), $3\times10^{6}$ c/s (unfilt.), detected; $\sim$12 MHz/W\strut\\\strut pump power 0.57 W\strut\\\strut pairs/pulse n.s. (76 MHz)} & n.s. & n.s. & \stk{0.97 $\pm$\,n.s. (3 + 8 nm, 0.57 W)$^{i}$\\0.9720(1) (Table I, 1.2 MHz)\\0.93 $\pm$\,n.s. (unfiltered, 0.57 W)\\0.995 $\pm$\,n.s. (low power)} & No (raw data) \\
\rowcolor{rowgray}Sansoni \textit{et al.} 2017~\citeS{Sansoni2017} & \crt{counts/s n.s.; $(4.8 \pm 0.2)\times10^{6}$ pairs/(s$\cdot$nm$\cdot$mW)\strut\\\strut (pump type for this figure n.s.)\strut\\\strut pump power n.s.\strut\\\strut pairs/pulse n.s. (rep.\ rate n.s.)} & n.s. & $2.694 \pm 0.046$ & $0.973 \pm 0.003$ & n.s. \\
\bottomrule
\end{tabular}}
\par\vspace{3pt}{\scriptsize\raggedright Continued on next page. n.s.\ = not explicitly stated in the source; $\pm$\,n.s.\ = no uncertainty stated. \textbf{Bold} = figures of merit for comparison with this work.\par}
\end{minipage}
\clearpage
\noindent\begin{minipage}{\linewidth}\centering
\adjustbox{max width=\linewidth, max totalheight=0.82\textheight}{%
\begin{tabular}{lw{c}{164pt}w{c}{170pt}w{c}{88pt}w{c}{148pt}w{c}{84pt}}
\toprule
\rowcolor{black}\multicolumn{6}{c}{\color{white}Table S2. Survey of Pulsed Polarization-Entangled SPDC Sources: Performance (continued)} \\
\rowcolor{black}\color{white}Source & \color{white}\stk{Count Rate /\\Brightness} & \color{white}\stk{Visibility\\(H/V, D/A)} & \color{white}$S$ & \color{white}Fidelity & \color{white}\stk{Accidentals\\Subtracted} \\
\midrule
\stk{Schlager \textit{et al.} 2017~\citeS{Schlager2017}\\(arXiv)} & \crt{$\sim$4 c/s coinc., $\sim$870 c/s singles (detected)\strut\\\strut pump power $\sim$250 $\mu$W\strut\\\strut pairs/pulse n.s. (rep.\ rate n.s.)} & \stk{Raw (max.): H/V 0.78(3), D/A 0.68(3),\\R/L 0.68(3)} & n.s. & \stk{93.0(6)\%, 93.2(6)\%, 92.2(7)\%\\(delays 0, $+\Delta\tau$, $-\Delta\tau$)} & \stk{Yes (tomography)\\No (visibility)} \\
\rowcolor{rowgray}Meyer-Scott \textit{et al.} 2018~\citeS{MeyerScott2018} & \crt{$(3.5\pm0.1)\times10^{6}$ pairs/(s$\cdot$mW) measured, $2.9\times10^{6}$ pairs/(mode$\cdot$s$\cdot$mW) losses removed\strut\\\strut pump power n.s. (rates given per mW; tomography at $\sim$59,000 pairs/s)\strut\\\strut pairs/pulse 0.003 (HOM) (rep.\ rate n.s.)} & \stk{H/V $96.0 \pm 0.1$\%\\D/A $94.3 \pm 0.1$\%} & n.s. & \stk{$0.9578 \pm 0.0004$\\($\sim$59,000 pairs/s)} & \stk{n.s. (polarization)\\No (HOM)} \\
Kim \textit{et al.} 2019~\citeS{Kim2019} & \crt{singles $\sim$32 kHz (detected); coinc.\ n.s.\strut\\\strut pump power 1 mW\strut\\\strut pairs/pulse 0.046 (inferred) (20 MHz)} & \stk{Phase scan: raw $0.88 \pm 0.01$, net $0.97 \pm 0.01$\\$\Phi^+$ H/V, D/A: raw $0.89 \pm 0.01$,\\net $0.97 \pm 0.01$} & \stk{$2.4878 \pm 0.0370$ raw\\$2.7194 \pm 0.0396$ net} & \stk{0.851 / 0.834 raw $\pm$\,n.s.\\0.965 / 0.952 net $\pm$\,n.s.\\($\Phi^+$ / $\Psi^+$)} & Both \\
\rowcolor{rowgray}\stk{Shukhin \textit{et al.} 2025~\citeS{Shukhin2025}\\(arXiv)} & \crt{$\sim$6 kHz coinc., $\sim$20 kHz singles (detected), $\sim$67 kHz/mW (inferred)\strut\\\strut pump power 1 mW\strut\\\strut pairs/pulse n.s.; $\mu\approx0.1$ (estimated, 620 mW) (76 MHz)} & \stk{H 0.94, V 1.00, D 0.90, A 0.90 $\pm$\,n.s.\\mean H/V 97\%, D/A 90\% (45 mW)} & $2.747 \pm 0.004$ & $0.963 \pm 0.001$ & n.s. \\
\stk{Grayson \textit{et al.} 2026~\citeS{Grayson2026S}\\(arXiv)} & \crt{$128{,}600 \pm 400$ pairs/s (measured), $2050 \pm 50$ pairs/(s$\cdot$mW)\strut\\\strut pump power $62.8 \pm 0.2$ mW\strut\\\strut pairs/pulse n.s. (100 MHz)} & \stk{H $99.7 \pm 0.1$\%, V $99.8 \pm 0.2$\%\\{\boldmath\bfseries D $99.1 \pm 0.1$\%, A $99.1 \pm 0.1$\%}\\mean $99.11 \pm 0.01$\% (pump power n.s.)} & n.s. & n.s. & n.s. \\
\rowcolor{rowgray}Kuo \textit{et al.} 2026~\citeS{Kuo2026S} & \crt{$6.05\times10^{3}$ c/s (detected), $1.4\times10^{4}$ pairs/s/mW (inferred)\strut\\\strut pump power 51 mW\strut\\\strut pairs/pulse n.s. (76 MHz)} & \stk{H $0.987 \pm 0.007$, V $0.982 \pm 0.005$\\D $0.983 \pm 0.006$, A $0.983 \pm 0.007$\\mean $0.984 \pm 0.003$ (44 mW, QWP comp.)} & {\boldmath\bfseries $2.801 \pm 0.014$} & n.s. & n.s. \\
\bottomrule
\end{tabular}}
\par\vspace{3pt}{\scriptsize\raggedright Continued on next page. n.s.\ = not explicitly stated in the source; $\pm$\,n.s.\ = no uncertainty stated. \textbf{Bold} = figures of merit for comparison with this work.\par}
\end{minipage}
\clearpage
\noindent\begin{minipage}{\linewidth}\centering
\adjustbox{max width=\linewidth, max totalheight=0.82\textheight}{%
\begin{tabular}{lw{c}{164pt}w{c}{170pt}w{c}{88pt}w{c}{148pt}w{c}{84pt}}
\toprule
\rowcolor{black}\multicolumn{6}{c}{\color{white}Table S2. Survey of Pulsed Polarization-Entangled SPDC Sources: Performance (continued)} \\
\rowcolor{black}\color{white}Source & \color{white}\stk{Count Rate /\\Brightness} & \color{white}\stk{Visibility\\(H/V, D/A)} & \color{white}$S$ & \color{white}Fidelity & \color{white}\stk{Accidentals\\Subtracted} \\
\midrule
\multicolumn{6}{c}{Outside the Survey Criteria} \\
\multicolumn{6}{l}{\textit{Beam displacer, CW pump}} \\
\stk{Lohrmann \textit{et al.} 2020~\citeS{Lohrmann2020}\\(arXiv)} & \crt{0.560 Mpairs/s/mW (broadband pump), 1.2 Mpairs/s/mW (narrowband, degenerate), measured\strut\\\strut pump power $\approx$10 $\mu$W (broadband), 5 $\mu$W (narrowband)\strut\\\strut pairs/pulse n.s. (CW)} & \stk{Broadband: H/V $99.0 \pm 0.2$\%, D/A $96.4 \pm 0.4$\%\\(average 97.7\%)\\Narrowband: H/V $99.2 \pm 0.2$\%, D/A $98.4 \pm 0.2$\%} & n.s. & n.s. & No \\
\rowcolor{rowgray}\stk{Shen \textit{et al.} 2022~\citeS{Shen2022}\\(arXiv)} & \crt{$13{,}012 \pm 14$ c/s (detected, local); $>10^{6}$ pairs/s/mW (inferred)\strut\\\strut pump power 380 $\mu$W\strut\\\strut pairs/pulse n.s. (CW)} & \stk{H/V $99.7 \pm 0.1$\%, D/A $95.5 \pm 0.1$\% (raw, local)\\mean $97.6 \pm 0.1$\% raw, $97.8 \pm 0.1$\% corr.\\after 50 km (15 mW): $92.5 \pm 0.1$\% raw} & n.s. & n.s. & \stk{Both (raw and\\background-corrected)} \\
\stk{Hong \textit{et al.} 2024~\citeS{Hong2024}\\(arXiv)} & \crt{$\sim$7000 coinc. per 20 s (from Fig.~3)\strut\\\strut pump power n.s.\strut\\\strut pairs/pulse n.s. (CW)} & \stk{H/V $98.4 \pm 0.1$\%\\D/A $94.7 \pm 0.2$\%} & $2.75 \pm 0.01$ & $0.975 \pm 0.004$ & n.s. \\
\rowcolor{rowgray}\stk{Oh \& Jennewein 2024~\citeS{Oh2024}\\(arXiv)} & \crt{$33.33 \pm 0.05$ kHz coinc. (background-subtr.); pair rate $2.92 \pm 0.12$ MHz\strut\\\strut pump power 1.0 mW\strut\\\strut pairs/pulse n.s. (CW)} & \stk{$98.8$, $95.5$, $98.6$, $95.4$ ($\pm 0.5$)\%\\(bases not assigned in text)\\mean $97.1 \pm 0.3$\%$^{h}$} & $2.75 \pm 0.03$ & n.s. & \stk{Yes (background-subtr.\\counts, Fig.~6)} \\
\multicolumn{6}{l}{\textit{Non-degenerate, CW pump, other geometries}} \\
\stk{Stuart \textit{et al.} 2013~\citeS{Stuart2013}\\(arXiv)} & \crt{CW: $\sim$500 c/s; pulsed: n.s.\strut\\\strut pump power CW: $\sim$2 mW; pulsed: n.s.\strut\\\strut pairs/pulse n.s. (rep.\ rate n.s.)} & \stk{$99.1 \pm 0.7$\% / $97.4 \pm 0.9$\%\\(CW, basis n.s.); pulsed: n.s.} & \stk{$2.757 \pm 0.008$ (CW)\\pulsed: n.s.} & \stk{n.s.\ (tangle 0.905 $\pm$\,n.s., CW;\\up to 0.901 $\pm$\,n.s., pulsed)} & n.s. \\
\multicolumn{6}{l}{\textit{Other reasons (see first page)}} \\
Herrmann \textit{et al.} 2013~\citeS{Herrmann2013} & \crt{counts/s n.s.; $\approx7\times10^{3}$ pairs/(s$\cdot$mW$\cdot$GHz) (estimated)\strut\\\strut pump power 16 mW (no FBG), 6 mW (FBG)\strut\\\strut pairs/pulse n.s.; $\alpha\approx0.08$, 0.03 per coinc.\ window (rep.\ rate n.s.)} & \stk{$\sim$70\% (no FBG, 16 mW)\\net $>$95\% (FBG, 6 mW)\\(per basis in Fig.~8)} & $2.57 \pm 0.06$ & n.s. & Yes (net) \\
\rowcolor{rowgray}\stk{Lee \textit{et al.} 2021~\citeS{Lee2021}\\(arXiv)} & \crt{$\sim$900 c/s raw (Fig.~5), $2.1(2)\times10^{-6}$ cps/mW$^{2}$ per pulse (inferred)\strut\\\strut pump power 20 mW\strut\\\strut pairs/pulse n.s. (76 MHz)} & \stk{H/V $98.3 \pm 0.9$\% / $96.5 \pm 1.1$\%\\D/A $93.8 \pm 1.4$\% / $93.5 \pm 1.4$\%\\mean $95.5 \pm 0.6$\% (raw, 20 mW)} & $2.70 \pm 0.04$ & n.s. & No (raw) \\
\bottomrule
\end{tabular}}
\par\vspace{3pt}{\scriptsize\raggedright n.s.\ = not explicitly stated in the source; $\pm$\,n.s.\ = no uncertainty stated. \textbf{Bold} = figures of merit for comparison with this work.\\ Visibility: two-photon fringe visibility in the H/V and D/A ($\pm45^{\circ}$) bases; R/L = circular basis; ``basis n.s.''\ where the paper does not tie the value to a basis. Fidelity: tomographic fidelity to the target Bell state.\\ Count rate / brightness: line 1 = count rate, labelled detected or inferred as in the source; line 2 = pump power; line 3 = pairs (or photons) per pulse, with repetition rate in parentheses. ``from Fig.''\ = value read from a figure in the source, not stated in its text. ``Inferred generation'' = pair rate inferred by the authors after correcting for losses.\\ $^{a}$PRA 63, 062301. $^{b}$PRA 63, 060301(R), the earliest pulsed non-degenerate polarization Bell-state source found. $^{f}$Printed as ``a coincidence rate of 250 coincidences/s pairs/s/mW/nm''; the unit cannot be determined from the text. $^{g}$Values in parentheses as printed; the paper does not define them. Visibilities are listed for the four settings of one analyser. $^{h}$The arXiv v3 full text gives $97.1 \pm 0.3$\%; the arXiv listing abstract gives $96.6 \pm 0.3$\%. $^{i}$Wang \textit{et al.}: fidelity from populations and coherences, $F = (\langle P\rangle + \langle C\rangle)/2$, not from tomography.\\ (arXiv) = values read from the arXiv version, not the published article.\par}
\end{minipage}
\end{landscape}
\restoregeometry
\clearpage
\pagestyle{plain}

\section{Pump spectrum at different pump powers}\label{sec:supp_pump}

\begin{figure}[H]
\centering
\includegraphics[width=0.6\textwidth]{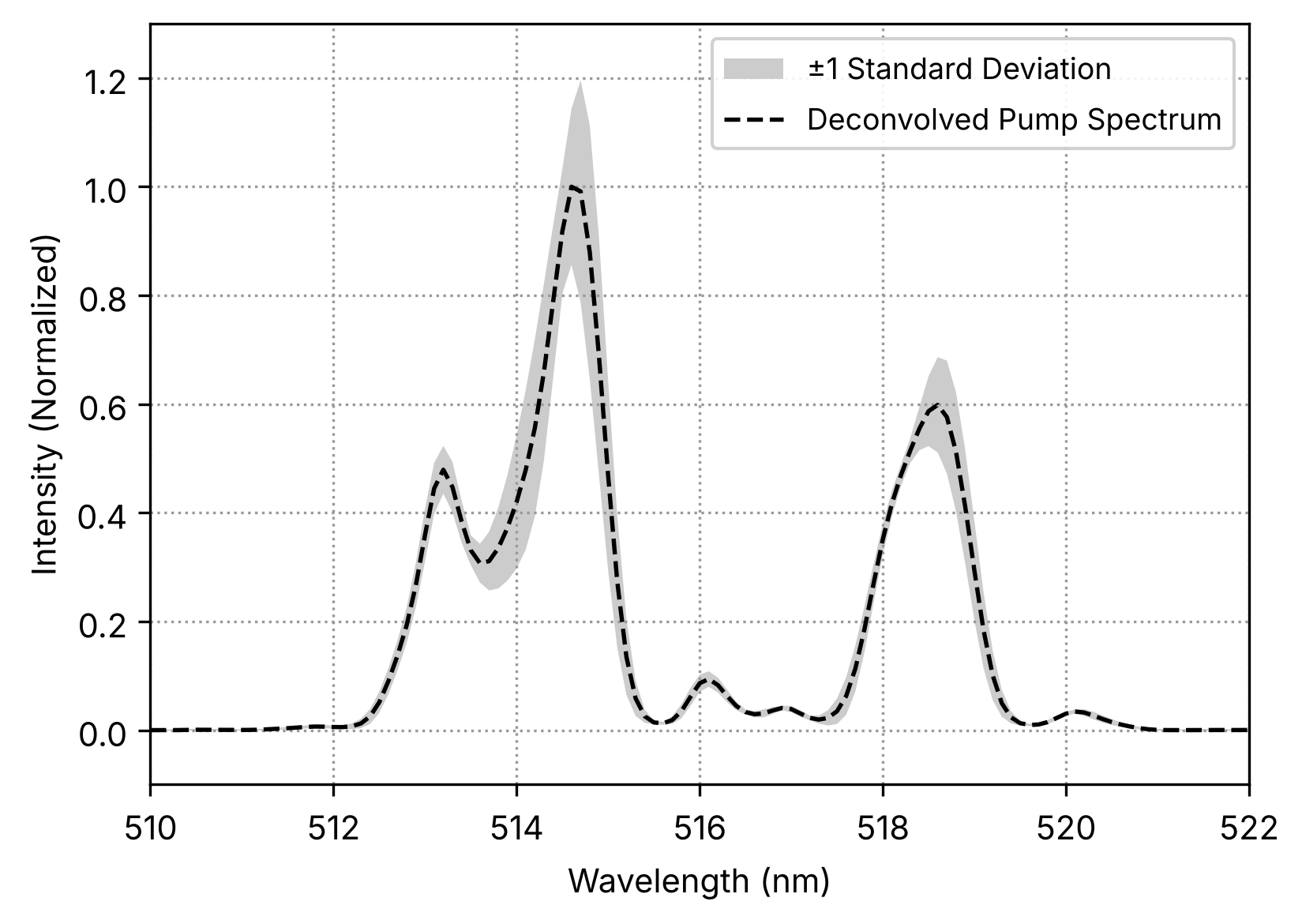}
\caption{Pump spectrum at 0.04~mW at the crystal.}
\label{fig:S_pump_004}
\end{figure}

\begin{figure}[H]
\centering
\includegraphics[width=0.6\textwidth]{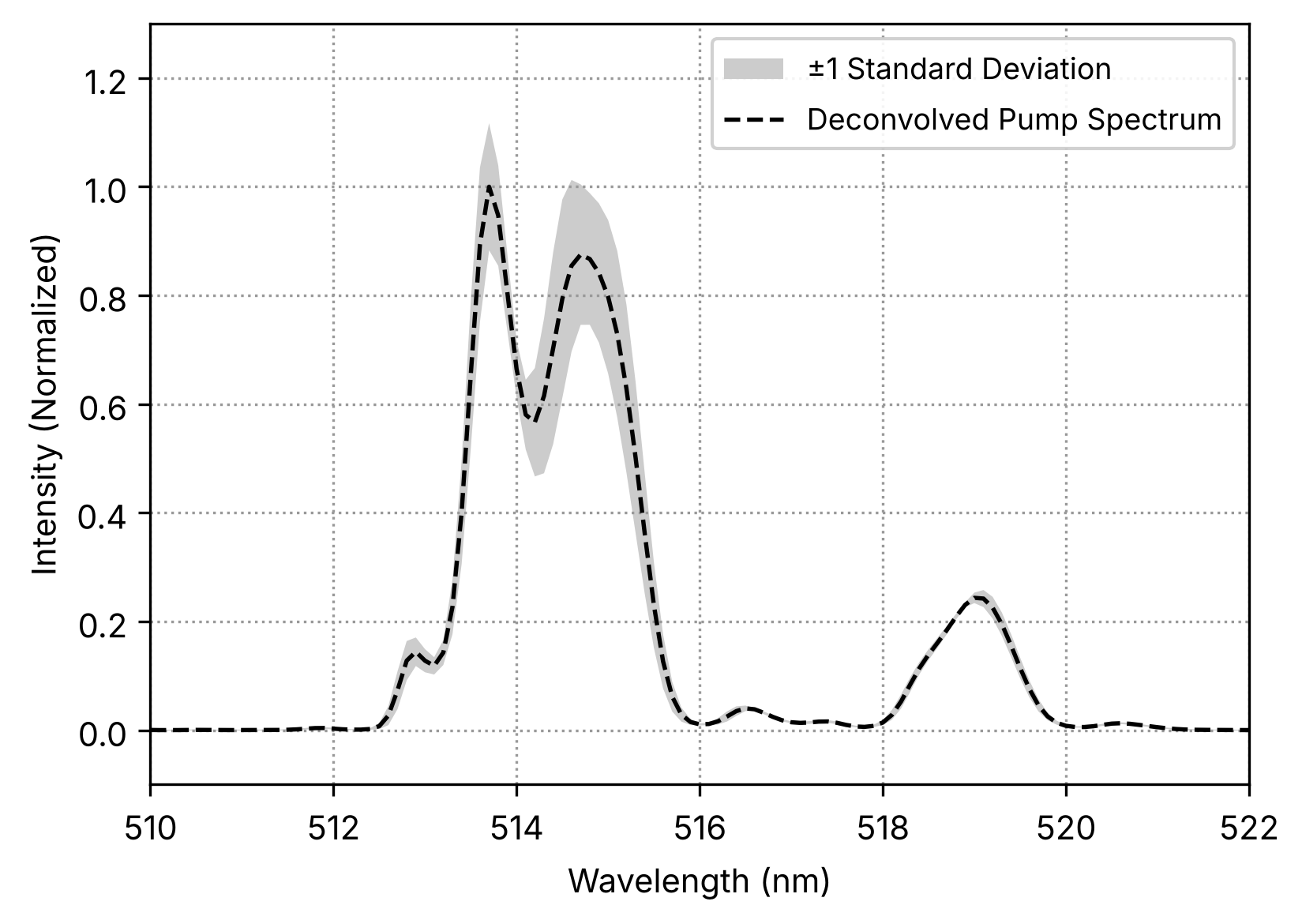}
\caption{Pump spectrum at 0.2~mW at the crystal, the operating power used in all other measurements (Figure~\ref{Figure Pump Spectrum}).}
\label{fig:S_pump_02}
\end{figure}

\begin{figure}[H]
\centering
\includegraphics[width=0.6\textwidth]{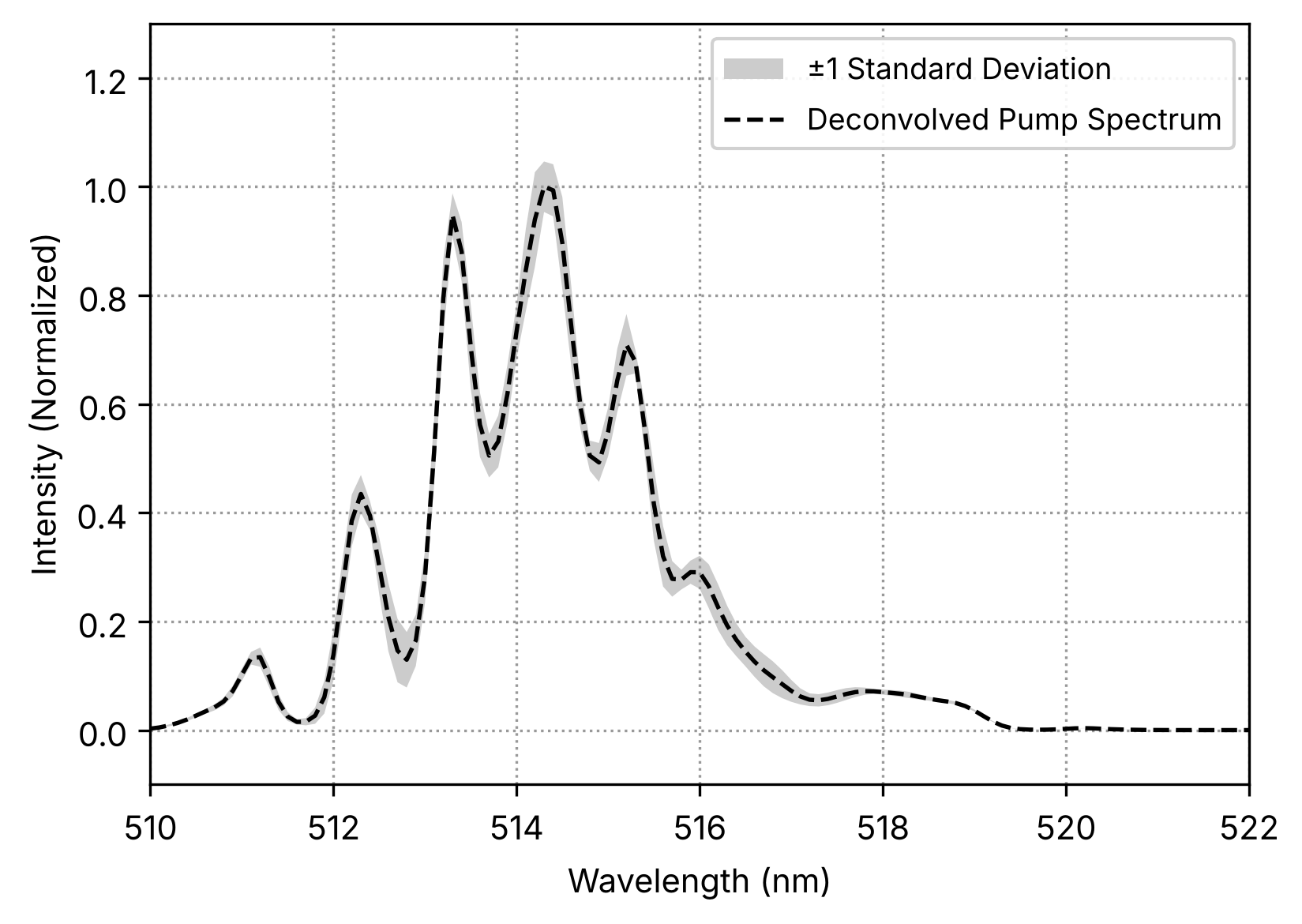}
\caption{Pump spectrum at 2~mW at the crystal.}
\label{fig:S_pump_2}
\end{figure}

Figures~\ref{fig:S_pump_004}--\ref{fig:S_pump_2} show the pump spectrum after the polarization maintaining fiber at three pump powers, measured and de-convolved in the same way as Figure~\ref{Figure Pump Spectrum}.

\clearpage
\bibliographystyleS{unsrt}
\bibliographyS{pulsed_sources}

\end{document}